\ifdefined\IfFormatAtLeastTF
  \PassOptionsToClass{nonacm}{acmart}
\fi
\documentclass[acmsmall,screen]{acmart}
\usepackage[english]{babel}
\usepackage{amsmath,amsthm,amsfonts}
\usepackage{mathtools}
\usepackage{graphicx,subcaption,booktabs}
\usepackage{enumitem,flafter,placeins}
\providecommand{\Description}[2][]{}
\hypersetup{colorlinks=true,breaklinks=true,urlcolor=blue,
  citecolor=blue,linkcolor=blue,bookmarksopen=false,draft=false}

\setcopyright{none}
\acmDOI{}
\acmISBN{}
\authorsaddresses{}
\ifdefined\IfFormatAtLeastTF\else
  \renewcommand{\footnotetextcopyrightpermission}[1]{}
\fi
\fancypagestyle{preprint}{%
  \fancyhf{}

  \fancyhead[LE,RO]{\small\thepage}
  \fancyhead[RE]{\small\shortauthors}
  \fancyhead[LO]{\small\shorttitle}}
\fancypagestyle{preprintfirst}{%
  \fancyhf{}

  \fancyfoot[C]{\small\thepage}}

\newtheorem{thm}{Theorem}[section]
\theoremstyle{definition}
\newtheorem{assumption}[thm]{Assumption}
\theoremstyle{remark}
\newtheorem{example}[thm]{Example}
\newtheorem{remark}{Remark}
\numberwithin{equation}{section}

\bibpunct[, ]{[}{]}{,}{n}{}{,}
\begin{document}
\hypersetup{linkcolor=ACMDarkBlue,citecolor=ACMDarkBlue,urlcolor=ACMDarkBlue}

\title[Stochastic Threshold Clocks]{Stochastic Threshold Clocks: Quorum Quantiles and Critical Retry Timeouts}

\author{Sebastian M\"uller}
\affiliation{\institution{Aix-Marseille Universit\'e}\country{France}}
\author{Alexandre Reiffers-Masson}
\affiliation{\institution{IMT Atlantique}\city{Brest}\country{France}}
\renewcommand{\shortauthors}{S. M\"uller and A. Reiffers-Masson}

\begin{abstract}
\textbf{Abstract:} Byzantine fault-tolerant (BFT) consensus protocols use deterministic quorum rules, but the time at which a quorum forms is governed by stochastic network delays and by the timeouts that trigger retries.

We introduce \emph{Stochastic Threshold Clocks} (STCs), a timing abstraction in which a validator's clock ticks when it has collected a threshold of distinct round replies. An STC is specified by a request schedule and a per-peer reply distribution. Under one-shot broadcast at round entry, quorum formation is an order statistic: in the BFT scaling, with all peers eligible and reply probability \(p>2/3\), the tick time concentrates at a quantile of the per-peer reply distribution, while silent Byzantine peers can force a validator to wait for every remaining reply.

We then study retries with initial timeout \(\theta\) and backoff factor \(b\), which multiplies successive waiting intervals. Retries add traffic, which can make replies less likely or slower. We model this feedback at equilibrium and cap the effective load at a prescribed request-rate budget. Under continuity, finite-mean, and minimum-delay assumptions, the Critical Timeout Theorem gives a boundary \(\theta_c(b)\). Below this timeout boundary, generated request traffic meets or exceeds the budget at every equilibrium. Above it, at least one equilibrium has a request rate below the budget. When the load cap exceeds \(m/d_0\), where \(m\) is the number of peers and \(d_0\) is the minimum round-trip time, we give an explicit timeout bound sufficient to keep the equilibrium load below the cap; for periodic retries, we also prove an explicit lower bound on the critical timeout.

We compare predicted quorum waiting times, request counts, and equilibrium request rates with agent-based simulations. Analysis of one-way delay measurements illustrates how to choose retry timeouts from the predicted time to collect a quorum.
\end{abstract}

\maketitle
\hypersetup{pdfsubject={Stochastic Threshold Clocks}}
\pagestyle{preprint}
\thispagestyle{preprintfirst}

\section{Introduction}
Byzantine fault-tolerant (BFT) protocols such as Practical Byzantine Fault Tolerance (PBFT), HotStuff, and SBFT~\cite{CastroLiskov99,YinHotStuff19,SBFT19} rely on collecting messages from a quorum of validators to make progress. Throughout, we count only replies that the protocol accepts toward the current round's quorum and refer to them simply as \emph{replies}. The quorum rule specifies how many peer replies are required, but the time needed to collect them depends on communication delays and on which participants respond. Understanding this waiting time is therefore central to understanding the pace of protocol progress.

For communication, classical synchrony assumes a known upper bound on message delivery time. In the partial-synchrony model of Dwork, Lynch, and Stockmeyer~\cite{DLS88}, this bound may be unknown, or may hold only after an unknown time. These assumptions support worst-case progress guarantees, but do not specify how communication delays are distributed. In practice, delays vary across paths and over time~\cite{Bolot93,Paxson97Dynamics}. How does this variability affect the time a validator needs to collect a quorum and advance?

We introduce \emph{Stochastic Threshold Clocks} (STCs) to study how communication delays and missing replies affect quorum-based progress in consensus protocols. In this abstraction, a \emph{round} is a numbered stage in which a validator collects replies before advancing to the next stage. Validators may enter the same round at different times. An STC advances by one tick when a validator has collected replies for its current round from the required number of distinct validators. This abstraction isolates the quorum-waiting component of a protocol and lets us examine how its duration depends on the delay distribution, message loss, and the number of responding peers.

To describe this waiting process, we follow a single validator in a system of \(n\) validators, at most \(f\) of which are Byzantine. A quorum counts \(q\) distinct validators, including the collector itself. Its STC therefore ticks once it has received replies from \(q-1\) peers. The \emph{tick time} \(T\) is the elapsed time from round entry until the validator has collected these replies. Its cumulative distribution function (CDF), \(L(t)=\mathbb P(T\le t)\), gives the probability that the validator collects a quorum within time \(t\) of entering the round.

This tick time depends on when requests are sent and when peers reply. A request schedule specifies the sending times. An honest peer is eligible to reply once it has reached the requested round; we model Byzantine peers as silent. With honest reply times fixed, each additional valid reply can only advance the tick or leave it unchanged. Withholding therefore maximizes the wait among strategies that leave honest traffic unaffected. For a request to an eligible peer, \(p\) denotes the probability of a reply. Conditional on success, the round-trip time (RTT), measured from sending the request to receiving its reply, has cumulative distribution function \(D\). Section~\ref{sec:model} gives the formal model and its assumptions.

We first study the simplest request schedule: at round entry, the validator sends one request to each of \(m\) eligible peers and does not retry. We call this the \emph{one-shot} schedule. Its tick time \(T\) is therefore the time at which the \((q-1)\)-st distinct peer reply arrives. If fewer than \(q-1\) peers reply, the clock does not tick. Our analysis uses independent replies across peers, a common success probability \(p\), and a common distribution \(D\) of round-trip times for successful requests. The limit below requires \(D\) to be continuous and strictly increasing. In the BFT scaling \(n=3f+1\), \(q=2f+1\), we first consider the case where all \(m=3f\) peers are honest and eligible. If \(p>2/3\), the tick time concentrates near \(t_\star=D^{-1}(2/(3p))\) as \(f\to\infty\), where \(D^{-1}\) is the quantile function (Corollary~\ref{cor:broadcast-bft}). The validator can therefore advance without waiting for the slowest peers. If instead \(f\) peers withhold replies and all remaining \(m=2f\) peers are eligible, every remaining reply is needed. The last reply then determines the tick time, and a single failed request prevents the one-shot quorum.

To allow further attempts when replies are missing, we consider retries with initial waiting interval \(\theta>0\) and backoff factor \(b\ge1\), which multiplies successive waiting intervals. Each retry adds another request to the network, possibly while earlier requests are still in flight. The additional traffic can delay replies or increase losses, prompting further retries. Section~\ref{sec:critical-timeout} models this feedback by letting reply success and delay depend on the generated request rate.

We set a budget \(L_{\max}\) in requests per second per validator. For request rates above this budget, the model uses the reply conditions at \(L_{\max}\). For a chosen load, the model specifies reply success and delay. These reply conditions and the retry schedule determine the mean request count per validator and the mean duration of quorum collection. Their ratio gives the \emph{generated load}: the predicted rate of initial requests and retries. Below the budget, an \emph{equilibrium} is a load for which this predicted rate equals the load used to calculate the reply conditions. If the reply conditions at load \(L_{\max}\) produce a request rate of at least \(L_{\max}\), applying the cap returns the same load \(L_{\max}\). This is a \emph{saturated equilibrium}: the equilibrium load equals the budget. The \emph{least equilibrium} is the smallest load satisfying these conditions.

Under the assumptions of Section~\ref{sec:critical-timeout}, the Critical Timeout Theorem gives a boundary \(\theta_c(b)\) for each backoff factor \(b\). For \(\theta<\theta_c(b)\), generated request traffic meets or exceeds the budget at every equilibrium. For \(\theta>\theta_c(b)\), at least one equilibrium has a request rate below the budget.

Section~\ref{sec:recipe} examines which model inputs can be obtained from deployment measurements and illustrates timeout selection using these measurements and explicit modeling assumptions. A controlled experiment shows how changes in delay variability affect protocol progress. Section~\ref{sec:experiments} uses agent-based simulations to test the timing and traffic predictions and examine how retries affect protocol progress.

Together, the timing laws and saturation bounds provide a quantitative basis for choosing timeout and backoff parameters: estimate how long quorum formation takes and exclude retry settings that necessarily exhaust the modeled request-rate budget.

\paragraph*{Main Contributions.}
\begin{itemize}[itemsep=2pt]
\item \textbf{Quorum timing.} We introduce STCs to model quorum-based progress and derive the one-shot tick-time distribution and its BFT limit, distinguishing the case with all peers available from the case with \(f\) silent Byzantine peers (Corollary~\ref{cor:broadcast-bft}). Example~\ref{cor:lognormal-penalty} evaluates the resulting quantiles for lognormal RTTs.
\item \textbf{Retry timing and traffic.} We derive first-reply, quorum-time, and request-count formulas for periodic retries and exponential backoff (Section~\ref{sec:timeouts}, Theorem~\ref{thm:system-quorum-time}, Proposition~\ref{prop:system-messages-general}).
\item \textbf{Equilibrium saturation.} Under the model assumptions of Section~\ref{sec:critical-timeout}, the least equilibrium load is nonincreasing in \(\theta\). Theorem~\ref{thm:congestion-collapse} proves that every equilibrium is saturated when retry intervals are sufficiently short. It gives an explicit upper bound on the critical timeout when the request-rate budget is sufficiently large, and a lower bound for periodic retries.
\item \textbf{Experiments and tuning.} Agent-based simulations compare theoretical predictions with measurements of the mean time until a quorum of validators advances and the mean request count per validator. They also compare measured generated load with the equilibrium prediction near the critical timeout and quantify how timeout and backoff affect progress in rounds per second (Section~\ref{sec:experiments}). Deployment measurements and a controlled experiment relate delay variability to protocol progress (Section~\ref{sec:recipe}). A worked tuning example states which inputs come from telemetry and which remain assumptions (Section~\ref{sec:recipe-applied}).
\end{itemize}

\section{Related Work}\label{sec:related}
Our analysis concerns the time needed to collect a quorum, the traffic generated by retries, and the feedback between them. Retry traffic can delay replies or increase losses, prompting further retries. We relate these questions to consensus protocols, clock synchronization, and models of latency and congestion.

\paragraph*{Partial synchrony.}
Dwork, Lynch, and Stockmeyer~\cite{DLS88} study consensus when timing bounds are unknown or are guaranteed only after an unknown time. These assumptions support progress guarantees, but do not specify the distribution of quorum waiting times. STCs study this waiting time under explicit assumptions on reply success and delay.

\paragraph*{Leader-based consensus.}
PBFT~\cite{CastroLiskov99}, HotStuff~\cite{YinHotStuff19}, SBFT~\cite{SBFT19}, and Tendermint~\cite{TendermintThesis16} collect quorum votes or acknowledgments and use timing mechanisms to coordinate changes of leader. An STC isolates the waiting time for a fixed quorum rule and complements analyses of protocol safety and liveness by describing the distribution of quorum waiting times.

\paragraph*{Threshold clocks.}
Lamport's logical clocks~\cite{Lamport78} assign timestamps to order events. Threshold Logical Clocks~\cite{FordTLC2019} use message thresholds to pace logical time. Que Sera Consensus and QuePaxa~\cite{QSC2020,QuePaxa2023} use these clocks to coordinate steps in asynchronous agreement protocols. STCs complement this logical coordination by describing the distribution of the elapsed time needed to collect a quorum under specified reply laws.

\paragraph*{Latency and throughput.}
Pipes~\cite{Pipes2025} models worst-case latency in broadcast and state-machine replication as a function of bandwidth, network delay, system size, and transaction arrival rate. Its analysis assumes reliable delivery and correct processors, and identifies throughput bottlenecks. The authors highlight how delay variability interacts with quorum size and leave expected latency for future work; transport retransmissions are also outside their model~\cite[Section~8]{Pipes2025}. Our analysis quantifies how reply variability and peer-request retries affect quorum waiting times and generated request traffic.

\paragraph*{Clock synchronization and counting.}
Self-stabilizing algorithms recover correct behavior from arbitrary initial states. Dolev and Welch~\cite{DolevWelch2004} synchronize bounded clocks despite Byzantine faults. Lenzen and Rybicki~\cite{LenzenRybicki2019} reduce pulse synchronization, generating ticks at approximately the same time across nodes, to synchronous binary consensus under bounded communication delays and clock drift. Charron-Bost and Penet de Monterno~\cite{CharronBostPenet2023} bound synchronization time under connectivity assumptions on randomly changing communication graphs. Bastide et al.~\cite{BastideGiakkoupisSaribekyan2021} give synchronization algorithms using one-bit messages obtained from randomly chosen peers in synchronous rounds. Related work constructs self-stabilizing synchronous counters~\cite{DolevCounting2016} and fault-tolerant pulse generators in asynchronous logic~\cite{DolevTick2014}. These works analyse clock agreement, stabilization time, and the state or communication resources needed for synchronization. We derive the distribution of the time to collect a quorum from peer reply laws and a request schedule. For retries, we also derive the expected request count; together with the mean waiting time, it determines the generated load in our model of retry feedback.

\paragraph*{Population protocols and phase clocks.}
Angluin et al.~\cite{AngluinAspnesEisenstatRuppert2007} characterize computation by anonymous finite-state agents interacting in pairs. Berenbrink et al.~\cite{BerenbrinkPhase2022} construct a phase clock for random pair interactions and bound, with high probability, the number of interactions needed to recover synchronization from arbitrary states. They use it for a majority protocol that adapts to changing inputs. Aspnes's clocked population protocols~\cite{Aspnes2021} extend the computational model with signals marking convergence after infinitely many interactions. These works address computability or coordination through pair interactions and convergence signals. For STCs, we derive the waiting-time distribution for collecting replies from distinct peers. In the crash-free BFT scaling with one-shot requests, the quorum-quantile law connects reply success probability to a quantile of the reply-delay distribution in the large-system limit.

\paragraph*{Backoff and adaptive timeouts.}
Exponential backoff has been extensively studied for shared channels, where simultaneous transmissions can collide. Aldous~\cite{Aldous1987}, Goodman et al.~\cite{GoodmanGreenbergMadrasMarch1988}, H\aa stad et al.~\cite{HastadLeightonRogoff1996}, and Goldberg et al.~\cite{GoldbergJerrumKannanPaterson2004} study stability or capacity under different arrival and contention models. Bender et al.~\cite{BenderFinemanGilbertYoung2016,BenderFinemanGilbertYoung2019} give a modified backoff protocol with constant expected throughput when a constant fraction of slots is undisrupted, and bounds on the expected number of channel-access attempts. Adaptive RTT estimation and retransmission timers also have established foundations~\cite{KarnPartridge1991,Jacobson1988,RFC6298}. These results concern successful channel access or packet delivery. We derive timing and request-count formulas for periodic retries and exponential backoff that stop upon collecting a quorum from distinct peers. The ratio of mean request count to mean waiting time gives the generated request rate in our equilibrium model.

\paragraph*{Retry-induced congestion.}
MSF-Model~\cite{HabibiEtAl2024} uses queueing analysis to study how retries can sustain overload after the disturbance that triggered it has ended, a form of metastable failure. It tracks both queued requests and requests waiting to retry. Our equilibrium model derives the generated request rate from the mean quorum time and request count. By coupling this rate to load-dependent reply laws, we prove a critical timeout below which every equilibrium is saturated and above which an equilibrium below the budget exists.

\section{Model}\label{sec:model}

This section introduces the stochastic model used throughout the paper. We define the validators, quorum rule, request schedules, and random reply times that determine the stochastic threshold clock.

There are \(n\ge2\) validators \(\mathcal N=\{1,\ldots,n\}\), at most \(f\) of which are Byzantine. Honest validators follow the protocol. We follow an honest validator \(i\), measuring time continuously from its entry into round \(r\). Validator \(i\) contacts peers to collect round-\(r\) replies from distinct validators. A reply is a message accepted by the surrounding protocol, such as a vote, proposal acknowledgment, or fetched block; the timing model records only its sender and arrival time. Validator \(i\) counts itself toward the threshold \(q\in\{1,\ldots,n\}\) and advances after receiving replies from \(q-1\) distinct peers. In the BFT scaling, \(q=2f+1\).

\begin{definition}[Stochastic threshold clock]\label{def:stc}
Fix a round \(r\) and a threshold \(q\in\{1,\dots,n\}\).
The clock of validator \(i\) has the state variable \(S_r(t)\subseteq\mathcal N\), the set consisting of \(i\) and the distinct peers whose round-\(r\) replies have been received by time \(t\).
We take \(S_r(0)=\{i\}\). Upon receiving a round-\(r\) reply from validator \(j\), the state updates as \(S_r(t)=S_r(t^-)\cup\{j\}\).
The clock \emph{ticks} when \(|S_r(t)|\ge q\). The corresponding (random) tick time is
\[
  T:=\inf\{t\ge 0:\ |S_r(t)|\ge q\}.
\]
\end{definition}
We write \(L(t)=\mathbb P(T\le t)\) for the CDF of the tick time. The distribution of \(T\) depends on the request schedule, the set of peers that can respond, and the reply distribution.

\paragraph*{Request schedule.}
A request schedule is a finite or infinite increasing sequence \(0\le s_0<s_1<\cdots\). At time \(s_k\), attempt \(k\), starting with \(k=0\), is sent to a peer if its reply is still missing and collection has not ended. The attempt may fail because of network loss or the peer's refusal to respond.

\paragraph*{Eligibility.}
An honest peer \(j\in\mathcal N\setminus\{i\}\) is eligible for round \(r\) if it has reached round \(r\) or later and can therefore provide a reply that counts toward the round-\(r\) quorum.

\paragraph*{Threat model.}
In the main analysis, Byzantine peers are modeled as silent and excluded from the eligible responder set. Network loss and delay affecting honest eligible peers are described by the per-peer reply law below. Selective Byzantine replies and adversarial delays are considered in Appendix~\ref{app:adversary}.

\paragraph*{Per-peer reply law.}
For each request attempt to an honest eligible peer, a reply arrives with probability \(p\in(0,1]\). Conditional on arrival, its round-trip time - from sending the request to receiving the reply - has CDF \(D\) on \(\mathbb R_+\). With probability \(1-p\), no reply arrives; we represent this outcome by a delay of \(+\infty\). Thus \(p\) describes network success among eligible peers, while Byzantine silence is accounted for through the eligible set and the parameter \(f\). Set \(p=1\) if every eligible request eventually yields a usable reply.

\begin{assumption}
 We assume that within a single round, attempts are \emph{independent}:
 \begin{enumerate}
\item across distinct honest peers \(j,j'\) (their replies use independent network samples), and
\item across distinct retry attempts to the same peer (different attempts are scheduled at distinct send times and use independent samples).
 \end{enumerate}
\end{assumption}
This independence is a modeling restriction. A shared queue or a common network disturbance can correlate replies across peers and retries. If all peers share the same random RTT \(X\) and \(p=1\), the one-shot wait equals \(X\) for any feasible quorum requiring a peer reply, however large the system grows. Appendix~\ref{app:broadcast-hetero} allows different peer distributions but retains independence.

In Sections~\ref{sec:broadcast-result}--\ref{sec:timeouts}, the reply law \((p,D)\) is fixed independently of the request traffic. Section~\ref{sec:critical-timeout} introduces load-dependent reply laws to study feedback between retries and congestion.

\paragraph*{Frozen eligibility.}
Write \(E\subseteq\mathcal N\setminus\{i\}\) for the eligible peer set and \(m:=|E|\). In Sections~\ref{sec:broadcast-result}--\ref{sec:timeouts}, we hold \(E\) fixed throughout collection (\emph{frozen eligibility}). If all honest peers have reached round \(r\), then \(n-1-f\le m\le n-1\); lagging honest peers can make \(m\) smaller. Validator \(i\) need not know \(E\) and may send requests to all peers; only replies from eligible peers count toward the quorum.

\begin{remark}[Why frozen eligibility]\label{rem:catchup}
Frozen eligibility isolates quorum collection from the evolution of peer rounds. It describes collections in which peers are already eligible or their eligibility remains unchanged while the validator waits. Peers catching up during collection can provide additional replies, but their advancement and the resulting traffic introduce interactions outside this analysis. Section~\ref{sec:round-advancement} explores changing eligibility through simulations; extending the analytical model to this setting remains future work.
\end{remark}

\section{The Quorum Quantile Law}\label{sec:broadcast-result}
We first study quorum formation when validator \(i\) sends one request to each eligible peer at round entry and does not retry. Under this \emph{one-shot schedule}, the clock ticks when replies from \(q-1\) distinct peers have arrived.

With the reply law \((p,D)\) fixed, each of the \(m\) eligible peers has replied by time \(t\) with probability \(pD(t)\). Independence makes the number of replies received by that time binomial, giving the exact tick-time distribution below. We then examine its behavior in the BFT scaling: with all peers available, quorum time concentrates at a reply-delay quantile; with \(f\) silent Byzantine peers, every remaining peer reply is needed.

\begin{proposition}[Broadcast tick law]\label{prop:broadcast}
Fix \(n\ge 2\), a threshold \(q\in\{2,\dots,n\}\), and an eligibility set \(E\subseteq\mathcal N\setminus\{i\}\) of size \(m:=|E|\ge q-1\).
Under the one-shot schedule, each \(j\in E\) replies independently with probability \(p\), and conditional on replying the RTT has CDF \(D\).
Let \(T_{\mathrm{br}}^{(m)}\) be the time for \(i\) to receive replies from \(q-1\) distinct peers in \(E\).
Then \(T_{\mathrm{br}}^{(m)}\) is the \((q-1)\)-st order statistic of independent and identically distributed (i.i.d.) defective delays with CDF \(t\mapsto pD(t)\).
Writing \(\mathrm{Bin}(m,u)\) for a binomial random variable with \(m\) trials and success probability \(u\), for every \(t\ge 0\),
\begin{equation}\label{eq:broadcast-cdf}
  \mathbb P\!\left(T_{\mathrm{br}}^{(m)}\le t\right)
  =\mathbb P\!\left(\mathrm{Bin}(m,pD(t))\ge q-1\right).
\end{equation}
\end{proposition}

In the BFT scaling \(n=3f+1\), \(q=2f+1\), quorum timing depends on the number of eligible peers. With all \(3f\) peers eligible, the required fraction is \(2/3\), leading to a quantile limit. With \(f\) silent Byzantine peers, only \(2f\) eligible peers remain and every reply is required.

\begin{corollary}[Quorum Quantile Law in two threat regimes]\label{cor:broadcast-bft}
Consider the BFT scaling \(n=3f+1\), \(q=2f+1\), and the one-shot schedule. Let \(m=|E|\) be the number of honest, caught-up peers of \(i\) (Section~\ref{sec:model}). Let \(T_f:=T_{\mathrm{br}}^{(m)}\), and assume \(D(0)=0\) and \(D\) is continuous and strictly increasing on \([0,\infty)\), with generalized inverse \(D^{-1}(u):=\inf\{t\ge 0:D(t)\ge u\}\). Then:
\begin{enumerate}[label=(\roman*),itemsep=2pt]
\item \emph{Crash-free regime} (\(m=3f\), zero Byzantine peers). If \(p>2/3\), then \(T_f\) converges to \(t_\star\) \emph{in probability} as \(f\to\infty\) (denoted \(T_f\xrightarrow[f\to\infty]{\mathbb P}t_\star\)) --- i.e., for every \(\varepsilon>0\), \(\mathbb P(|T_f-t_\star|>\varepsilon)\to 0\) --- where $t_\star := D^{-1}\!\left(\frac{2}{3p}\right)$, and \(\mathbb P(T_f<\infty)\to 1\). The limiting quorum time is the \(2/(3p)\)-quantile of the RTT distribution conditional on a successful reply; equivalently, \(pD(t_\star)=2/3\).
\item \emph{Byzantine worst case} (\(m=2f\), the \(f\) Byzantine peers silent). The threshold \(q-1=2f\) coincides with \(m\), so \(i\) must hear from \emph{all} \(m\) honest peers; the tick time is the maximum order statistic of \(m\) i.i.d.\ defective delays, with \(\mathbb P(T_f<\infty)=p^m\). Fix \(\eta\in(0,1)\). Whenever \(p>(1-\eta)^{1/m}\), the upper-tail quantile \(q_{1-\eta}(T_f):=\inf\{t:\mathbb P(T_f\le t)\ge 1-\eta\}\) is finite and satisfies
\[
  t_\star^{\mathrm{byz}}(\eta) := q_{1-\eta}(T_f) = D^{-1}\!\left(\frac{(1-\eta)^{1/m}}{p}\right);
\]
When \(p\le(1-\eta)^{1/m}\), this quantile is infinite: for every finite \(t\), \((pD(t))^m<1-\eta\). At equality, the eventual completion probability is exactly \(1-\eta\), but this level is reached only as \(t\to\infty\). For fixed \(p<1\), \(p^m\to0\) as \(m\to\infty\).
\end{enumerate}
\end{corollary}

With all peers available, quorum time approaches a fixed delay quantile. With \(f\) silent peers, it depends on the last honest reply and is more sensitive to loss and large delays.

\begin{example}[Lognormal delay quantiles]\label{cor:lognormal-penalty}
Assume \(\log\tau\sim\mathcal N(\mu_d,\sigma_d^2)\), where \(\mu_d\) and \(\sigma_d>0\) are the mean and standard deviation of the log RTT. Then \(D^{-1}(u)=\exp(\mu_d+\sigma_d\Phi_{\mathrm N}^{-1}(u))\) with \(\Phi_{\mathrm N}\) the standard normal CDF.
\begin{enumerate}[label=(\roman*),itemsep=2pt]
\item In the crash-free regime of Corollary~\ref{cor:broadcast-bft}(i),
\[
  t_\star=\exp\!\Bigl(\mu_d+\sigma_d\,\Phi_{\mathrm N}^{-1}\!\bigl(\tfrac{2}{3p}\bigr)\Bigr).
\]
\item In the Byzantine worst case of Corollary~\ref{cor:broadcast-bft}(ii), assuming \(p>(1-\eta)^{1/m}\) so that the quantile is finite,
\[
  t_\star^{\mathrm{byz}}(\eta)=\exp\!\Bigl(\mu_d+\sigma_d\,\Phi_{\mathrm N}^{-1}\!\bigl(\tfrac{(1-\eta)^{1/m}}{p}\bigr)\Bigr)\ \approx\ \exp\!\bigl(\mu_d+\sigma_d\sqrt{2\log(m/\eta)}\bigr) \quad\text{(\(p=1\))},
\]
using the Gaussian tail inversion \(\Phi_{\mathrm N}^{-1}(1-\varepsilon)\sim\sqrt{2\log(1/\varepsilon)}\), for \(p=1\) and fixed \(\eta\), \(\mu_d\), and \(\sigma_d\) as \(m\to\infty\).
\end{enumerate}
At fixed \(\mu_d\), a quantile above the median grows exponentially in \(\sigma_d\). For \(p=1\) and fixed \(\eta\), the coefficient in the Byzantine case grows as \(\sqrt{2\log m}\), whereas the crash-free coefficient is constant.
\end{example}

\begin{remark}[Scope of the lognormal model]\label{rem:lognormal-scope}
The lognormal distribution is used only to obtain explicit formulas in Example~\ref{cor:lognormal-penalty}. The Quorum Quantile Law (Corollary~\ref{cor:broadcast-bft}) holds for any continuous, strictly increasing \(D\). Section~\ref{sec:deployment-evidence} compares fitted distributions with one-way message delays measured between validators. A lognormal distribution fits some peers well, but these measurements do not directly establish a common RTT distribution. Appendix~\ref{app:lognormal-scope} gives further details on the scope and limitations of the lognormal model.
\end{remark}

Appendix~\ref{app:broadcast-hetero} extends the broadcast model to heterogeneous peers. Appendix~\ref{app:lognormal} records the lognormal formulas used above.

\section{Quorum Timing with Retries}\label{sec:timeouts}
Under the one-shot schedule, a failed request receives no further attempt. We now allow a validator to retry requests to peers whose replies are still missing, using periodic retries or exponential backoff. Keeping the reply law \((p,D)\) fixed, we derive the distribution of the first reply from each peer and the resulting quorum tick time. Proofs are given in Appendix~\ref{app:timeout-proofs}.

We replace the one-shot schedule with a \emph{retry-and-backoff schedule}, specified by an initial timeout \(\theta>0\) and a backoff base \(b\ge 1\). The base \(b\) selects one of two schedules: \(b=1\) is the \emph{periodic} schedule, in which retries are spaced by a fixed interval \(\theta\); \(b>1\) is \emph{exponential backoff}, in which successive retry intervals grow geometrically (for example, \(b=2\) doubles each successive interval). In both cases, for each peer \(j\in E\), validator \(i\) sends requests at times
\[
  s_k(\theta,b) := \theta\,a_k(b),\quad k=0,1,\ldots,
  \qquad
  a_k(b):=\begin{cases} k, & b=1,\\[2pt] \dfrac{b^k-1}{b-1}, & b>1, \end{cases}
\]
until the first reply from \(j\) arrives (or the round ends). The number of scheduled attempt times up to \(t\), before applying the stopping rules, is \(N_b(t)=\lfloor K_b(t)\rfloor+1\), where
\[
  K_b(t) := \begin{cases} t/\theta, & b=1, \\ \log_b\!\bigl(1+t(b-1)/\theta\bigr), & b>1. \end{cases}
\]
As before, we assume that each attempt succeeds independently with probability \(p\in(0,1]\); conditional on success, its RTT has CDF \(D\), independent across attempts and peers. We use \emph{accept-late-replies} semantics: timeouts do not cancel in-flight attempts; they only schedule additional attempts.

\noindent
For a fixed peer, a reply arrives by time \(t\) iff at least one attempt started at some time \(s_k(\theta,b)\le t\) succeeds and has RTT at most \(t-s_k(\theta,b)\). Let \(S_{\theta,b}\) be the first-reply time for a fixed peer under the schedule \(s_k(\theta,b)\), with collection continuing until that peer replies. The next proposition gives the resulting liveness curve \(p_{\theta,b}(t)=\mathbb P(S_{\theta,b}\le t)\).
\begin{proposition}[First-reply time under retry-and-backoff]\label{prop:timeout-first-reply}
The CDF of $S_{\theta,b}$ is given by
\begin{equation}\label{eq:timeout-cdf}
  p_{\theta,b}(t):=\mathbb P(S_{\theta,b}\le t)
  =1-\prod_{k=0}^{N_b(t)-1}\bigl(1-pD(t-s_k(\theta,b))\bigr),\qquad t\ge 0.
\end{equation}
For the periodic schedule (\(b=1\)) this specializes to \(p_{\theta,1}(t)=1-\prod_{k=0}^{\lfloor t/\theta\rfloor}(1-pD(t-k\theta))\).
Moreover, let \(\{S_{\theta,b,j}\}_{j\in E}\) be i.i.d.\ with CDF \(p_{\theta,b}\) from~\eqref{eq:timeout-cdf}, and let \(T_{\mathrm{br},\theta,b}^{(m)}\) be the tick time, i.e. the time to receive replies from \(q-1\) distinct eligible peers in \(E\).
Then for every \(t\ge 0\),
\begin{equation}\label{eq:timeout-quorum-cdf}
  \mathbb P\!\left(T_{\mathrm{br},\theta,b}^{(m)}\le t\right)
  =\mathbb P\!\left(\mathrm{Bin}(m,p_{\theta,b}(t))\ge q-1\right).
\end{equation}
\end{proposition}

\begin{remark}\label{cor:timeout-bft}
Assume full eligibility during the collection phase (\(m=n-1\)) and the BFT scaling \(n=3f+1\), \(q=2f+1\), so \(m=3f\). Let \(T_{f,\theta,b}:=T_{\mathrm{br},\theta,b}^{(3f)}\).
Assume \(p_{\theta,b}\) is continuous and strictly increasing and that there exists a unique \(t_{\star,\theta,b}\) such that \(p_{\theta,b}(t_{\star,\theta,b})=2/3\).
Then \(T_{f,\theta,b}\xrightarrow[f\to\infty]{\mathbb P}t_{\star,\theta,b}\), by the binomial-concentration argument of Corollary~\ref{cor:broadcast-bft} applied to \eqref{eq:timeout-quorum-cdf}.
\end{remark}

\begin{figure}[t]
    \centering

    \begin{subfigure}[t]{0.48\linewidth}
        \centering
        \includegraphics[width=0.9\linewidth]{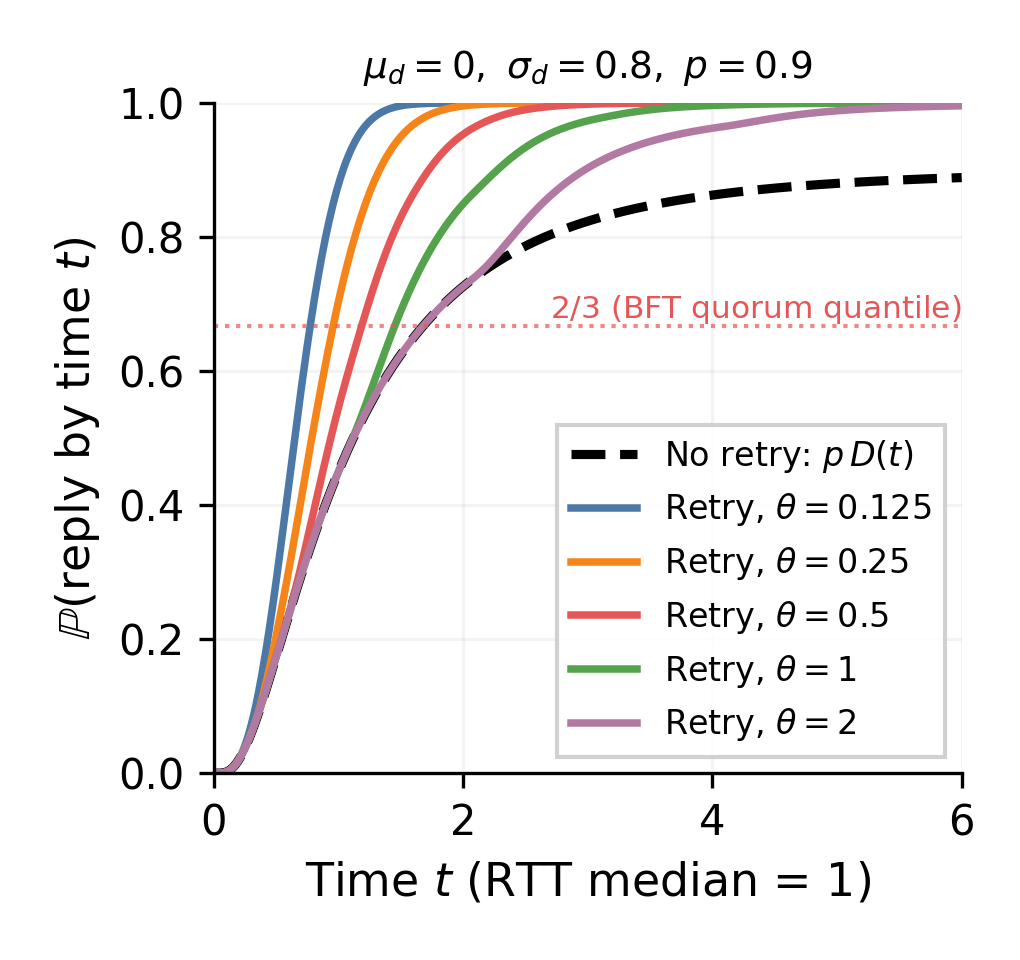}
        \caption{Per-peer first-reply CDF with and without retries
        for \(b=1\), varying \(\theta\).}
        \label{fig:retry-vs-noretry}
    \end{subfigure}
    \hfill
    \begin{subfigure}[t]{0.48\linewidth}
        \centering
        \includegraphics[width=0.9\linewidth]{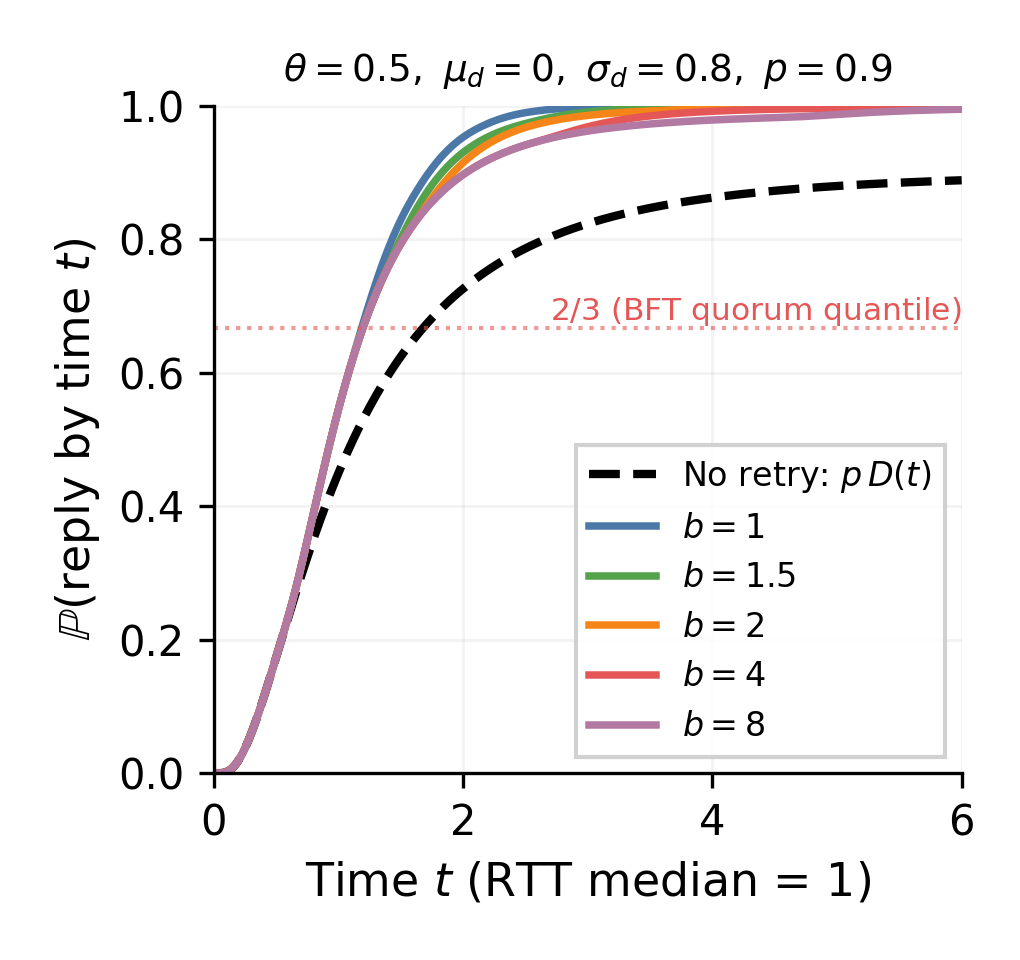}
        \caption{Per-peer first-reply CDF for fixed \(\theta=0.5\),
        varying the backoff base \(b\).}
        \label{fig:retry-vary-b}
    \end{subfigure}

    \caption{\textbf{Effect of retries on the per-peer first-reply CDF.}
    \textbf{(a)} Periodic retries (\(b=1\)) for
    \(\theta\in\{0.125,0.25,0.5,1,2\}\), compared with the no-retry
    curve \(pD(t)\). Decreasing \(\theta\) increases the probability of receiving a reply by a given time.
    \textbf{(b)} Effect of the backoff base \(b\) for fixed
    \(\theta=0.5\). Increasing \(b\) makes later retries sparser and
    therefore slows the convergence of \(p_{\theta,b}(t)\) toward one.
    In both panels, the RTT is lognormal with median normalized to \(1\).}
    \label{fig:retry-cdf}
\end{figure}

\paragraph*{Illustrations of \(p_{\theta,b}\).}
Figures~\ref{fig:retry-vs-noretry} and~\ref{fig:retry-vary-b} visualize the per-peer first-reply CDF~\eqref{eq:timeout-cdf} under lognormal RTTs. Figure~\ref{fig:retry-vs-noretry} fixes \(b=1\) (periodic) and varies \(\theta\), showing how retries lift the no-retry asymptote from \(p\) to \(1\) and shift the first-reply distribution toward earlier times as \(\theta\) decreases. Figure~\ref{fig:retry-vary-b} fixes \(\theta\) and varies the backoff base \(b\): as \(b\) grows the later attempts become farther apart, and for fixed \(\theta\) the finite-time curve approaches the CDF with one retry (attempts at \(0\) and \(\theta\)) rather than the no-retry curve, which it matches for \(t\le\theta\).

Timeouts trade latency for bandwidth by increasing request volume; exact message-complexity formulas appear in Appendix~\ref{app:messages}.

\section{The Critical Timeout Theorem}\label{sec:critical-timeout}
The analysis so far treats the per-attempt success probability \(p\) and RTT distribution \(D\) as \emph{exogenous}. In practice, the chosen schedule affects network conditions: short timeouts generate more retries and increase network load, which in turn affects \(p\) and \(D\) and can drive the system to saturation. To model the feedback between retries and network conditions, we make the
following approximations.

\begin{assumption}[Independent replies at fixed load]
\label{ass:frozen-load}
All validators start the same round at time \(0\) and use the same
retry-and-backoff schedule \((\theta,b)\). During the round, the
per-validator effective load \(\ell\) is constant, and hence the response
law \((p_{\ell},D_\ell)\) remains fixed.

At this frozen load, reply samples are independent across directed
validator--peer pairs and retry attempts. Under full eligibility, validator advancement times are therefore independent and identically distributed. Their common distribution is
the timeout-quorum distribution~\eqref{eq:timeout-quorum-cdf}
corresponding to \((p_{\ell},D_\ell)\).
\end{assumption}

\begin{assumption}[Full eligibility]
\label{ass:full-eligibility}
Throughout this section, every validator has all \(m:=n-1\) peers eligible to reply.
\end{assumption}

Full eligibility isolates the feedback between retries and network load from the effects of unavailable peers. Unlike the preceding timing analysis, this section does not include silent Byzantine peers. Eligible peers need not reply to every request: failed attempts are represented by \(1-p_{\ell}\).

The load \(\ell\) is measured in directed request attempts per second per
validator (msg/s/validator). At a fixed load \(\ell\), a request succeeds
with probability \(p_{\ell}\) and, conditional on success, has RTT CDF
\(D_\ell\). Hence, its probability of completing by time \(t\) is
$\pi_\ell(t):=p_{\ell}D_\ell(t).$

Fix a cap \(L_{\max}>0\) on the effective load and a backoff base \(b\ge1\).
Let \(h\) be the number of validators that must advance to the next round to reach a system-level quorum. Throughout the equilibrium analysis we assume that
\(2\le q\le n\) and \(h=q\).

\begin{assumption}[Regular response family]
\label{ass:load-response}
On \([0,L_{\max}]\), the success probability \(p_{\ell}\in(0,1]\) is
continuous and nonincreasing. Each \(D_\ell\) is a continuous CDF, and \(\ell\mapsto D_\ell(t)\) is continuous and nonincreasing for
every \(t\ge0\). There is a common \(d_0>0\) such that \(D_\ell(t)=0\)
for \(t<d_0\). With
\[
  p_\star:=p_{L_{\max}},\qquad a:=(m-q+2)(n-q+1),
\]
assume
\begin{equation}\label{eq:finite-mean-condition}
  b(1-p_\star)^a<1.
\end{equation}
\end{assumption}

Assumption~\ref{ass:load-response} captures the effect of congestion:
increasing the load cannot improve the probability of receiving a
response by a given time. Condition~\eqref{eq:finite-mean-condition}
ensures that the mean system-quorum time is finite even at the maximum
load; for periodic retries it follows from \(p_\star>0\).
For the numerical examples, let \(p_{\max}\in(0,1]\) be the success
probability at zero load and \(C_{\mathrm{cap}}>0\) the load scale over
which it decreases. We use
\begin{equation}\label{eq:congestion-curve}
    p_{\ell}
    =
    p_{\max}\exp\!\left(-\frac{\ell}{C_{\mathrm{cap}}}\right),
\end{equation}
while keeping \(D_\ell\) fixed.
Appendix~\ref{app:tuning} discusses the relation between \(L_{\max}\) and
the response scale \(C_{\mathrm{cap}}\).

Under Assumptions~\ref{ass:frozen-load} and
\ref{ass:full-eligibility}, let \(T_i\) denote the tick time of
validator \(i\), i.e., the time at which it has collected \(q-1\)
distinct peer replies. The random variables \(T_1,\ldots,T_n\) are
i.i.d.\ copies of the single-validator timeout-quorum time studied in
Section~\ref{sec:timeouts}, evaluated at the frozen response law
\((p_{\ell},D_\ell)\). We now define when enough validators have advanced and how many requests
have been generated by that time.
\begin{definition}[System-level quorum time and message count]
\label{def:system-quorum-time}
Let \(T_i\) be validator \(i\)'s local tick time at the fixed load \(\ell\).
For \(h\in\{1,\ldots,n\}\), define the system-level quorum time as
\[
Q^{(h)}_{\theta,b,\ell}
:=
\inf\left\{
t\geq0:
\left|\{i:T_i\leq t\}\right|\geq h
\right\}.
\]
Thus, \(Q^{(h)}_{\theta,b,\ell}\) is the first time at which at least \(h\) validators have advanced to the next round. Let \(M^{(h)}_{\theta,b,\ell}\) denote the total number of directed requests for this round sent by all validators up to \(Q^{(h)}_{\theta,b,\ell}\), with each validator stopping its requests when it advances.
\end{definition}

The exact CDF of \(Q^{(h)}\) and the expression for \(\mathbb E[M^{(h)}]\) are given in Appendix~\ref{app:messages}.

We relate \(\ell\) to the request rate generated at that load. We set \(h=q\) and suppress the superscript \(h\); the BFT case has \(q=2f+1\).
\[
  \bar Q(\theta,b,\ell):=\mathbb E[Q_{\theta,b,\ell}^{(h=q)}],\qquad
  C(\theta,b,\ell):=\frac1n\mathbb E[M_{\theta,b,\ell}^{(h=q)}],
\]
the expected system-level quorum time and the expected per-validator request count up to quorum, both at load \(\ell\). Define the generated request rate
\begin{equation}\label{eq:load-map}
  \Phi_{\theta,b}(\ell):=
    \frac{C(\theta,b,\ell)}{\bar Q(\theta,b,\ell)}.
\end{equation}
This is the ratio of the mean request count to the mean phase duration. For i.i.d.\ phases at fixed load with finite means, the long-run request rate per validator in~\eqref{eq:load-map} follows from the strong law applied to cumulative requests and elapsed time. It is generally different from the mean of the individual phase rates. Its units, like those of \(\ell\) and \(L_{\max}\), are requests/s/validator.
The equilibrium equation uses the capped map
\[
  \Gamma_{\theta,b}(\ell):=\min\{\Phi_{\theta,b}(\ell),\,L_{\max}\}.
\]
Feeding the capped rate back into the reply law is a modeling assumption. Section~\ref{sec:critical-timeout-residuals} retains two seconds of request history. Neither model tracks queued work.
We abbreviate \(\Phi_\theta,\ \Gamma_\theta\) in the periodic case \(b=1\).

An equilibrium satisfies \(\ell^\star=\Gamma_{\theta,b}(\ell^\star)\).
It is \emph{saturated} if \(\ell^\star=L_{\max}\), and \emph{unsaturated}
if \(\ell^\star<L_{\max}\).
At a saturated equilibrium, the generated request rate
\(\Phi_{\theta,b}(L_{\max})\) may exceed \(L_{\max}\); the cap limits its
effect on the response law. A physical rate limiter would change the
request schedule or delivery law and would need to be modeled separately.
Here saturation and nonsaturation refer to fixed points of \(\Gamma_{\theta,b}\).
They do not establish convergence of a dynamic load process or stability of
communication queues.

The equilibrium argument uses continuity in load and an ordering in the
timeout. Both follow from the response assumptions and the retry schedule.

\begin{lemma}[Finite means and continuity]\label{lem:load-continuity}
Under Assumptions~\ref{ass:frozen-load}, \ref{ass:full-eligibility}, and
\ref{ass:load-response}, for every \(\theta>0\),
\[
  d_0\le\bar Q(\theta,b,\ell)<\infty,\qquad
  m\le C(\theta,b,\ell)<\infty
  \quad (0\le\ell\le L_{\max}).
\]
Both means, and hence \(\ell\mapsto\Phi_{\theta,b}(\ell)\), are continuous.
\end{lemma}

\begin{lemma}[Ordering in the timeout]\label{lem:timeout-monotone}
Under the assumptions of Lemma~\ref{lem:load-continuity}, fix a frozen
load \(\ell\) and use accept-late-replies semantics with
\(s_k(\theta,b)=\theta a_k(b)\). Then
\(\theta\mapsto\Phi_{\theta,b}(\ell)\) is nonincreasing:
\[
  \theta_1\le\theta_2\quad\Longrightarrow\quad
  \Phi_{\theta_2,b}(\ell)\le\Phi_{\theta_1,b}(\ell).
\]
\end{lemma}

Increasing load can increase both the expected request count \(C\) and the expected time \(\bar Q\) until \(q\) validators advance, without increasing their ratio. For example, suppose
\(p_{\ell}=1\) and successful RTTs have the form \(d(\ell)+U\), where
\(U\) is uniform on \([0,w]\) for a fixed \(w>0\), and \(d\) is positive, continuous, and
increasing. If \(\theta>\max_\ell d(\ell)+w\), no retries occur.
Then \(C=m\) and \(\bar Q=d(\ell)+\kappa w\) for a constant
\(\kappa\in(0,1)\) determined by the quorum thresholds, so
\(\Phi=m/(d(\ell)+\kappa w)\) decreases with load.
The following elementary lemma requires only continuity of the load map.

\begin{lemma}[Least fixed point of a continuous interval map]\label{lem:scalar-fixed-point}
Let \(F:[0,L_{\max}]\to[0,L_{\max}]\) be continuous. Then
\[
  \ell^-(F):=\min\{\ell\in[0,L_{\max}]:F(\ell)\le\ell\}
\]
is its least fixed point. If \(F_2\le F_1\) pointwise, then
\(\ell^-(F_2)\le\ell^-(F_1)\). Neither map needs to be nondecreasing.
\end{lemma}

By Lemmas~\ref{lem:load-continuity} and~\ref{lem:timeout-monotone},
\(\Gamma_{\theta,b}\) is continuous in load and pointwise nonincreasing
in \(\theta\). Lemma~\ref{lem:scalar-fixed-point} therefore gives a least
fixed point \(\ell^\star(\theta,b)\), nonincreasing in \(\theta\).
This yields the following boundary between saturated and unsaturated
equilibria.

\begin{theorem}[Critical Timeout Theorem]
\label{thm:congestion-collapse}
Suppose Assumptions~\ref{ass:frozen-load},
\ref{ass:full-eligibility}, and
\ref{ass:load-response} hold, with accept-late-replies semantics and \(h=q\).
Fix \(b\geq1\) and \(L_{\max}>0\). For every \(\theta>0\),
\(\Gamma_{\theta,b}\) has a least fixed point
\(\ell^\star(\theta,b)\). Define the critical timeout
$\theta_c(b)
    :=
    \inf\left\{
        \theta>0:
        \ell^\star(\theta,b)<L_{\max}
    \right\},\qquad \inf\varnothing:=\infty.$

Then:

\begin{enumerate}[label=(\Alph*),itemsep=4pt]

\item \textbf{Saturation boundary.}
The critical timeout satisfies \(\theta_c(b)>0\). The equilibrium load
\(\ell^\star(\theta,b)\) is nonincreasing in
\(\theta\), and
\[
\begin{cases}
\ell^\star(\theta,b)=L_{\max},
    & \theta<\theta_c(b),\\[2mm]
\ell^\star(\theta,b)<L_{\max},
    & \theta>\theta_c(b).
\end{cases}
\]
No assertion is made at \(\theta=\theta_c(b)\).

\item \textbf{Upper bound.}
If \(L_{\max}>m/d_0\), then
\[
    \theta_c(b)\leq\theta_{\mathrm{stab}}(b),
\]
where
\begin{equation}
\label{eq:theta-c-bounds}
\theta_{\mathrm{stab}}(b)
:=
\begin{cases}
\dfrac{d_0(b-1)}
      {b^{L_{\max}d_0/m-1}-1},
      & b>1,\\[8pt]
\dfrac{m}{L_{\max}-m/d_0},
      & b=1.
\end{cases}
\end{equation}
Every fixed point is below \(L_{\max}\) when
\(\theta>\theta_{\mathrm{stab}}(b)\). In particular, \(\theta_c(b)<\infty\).

\item \textbf{Lower bound.}
For periodic retries (\(b=1\)),
\begin{equation}
\label{eq:theta-c-lower}
    \theta_c(1)
    \geq
    \frac{c_{n,m,q}}{L_{\max}}
    >0,
    \qquad
    c_{n,m,q}
    :=
    \frac{(n-q+1)(m-q+2)}{n}.
\end{equation}
For \(n=3f+1\), \(m=3f\), and \(q=2f+1\),
\[
    c_{n,m,q}
    =
    \frac{(f+1)^2}{3f+1}
    \sim \frac{m}{9}.
\]

\end{enumerate}
\end{theorem}

\noindent\textbf{Proof idea.} Continuity and timeout ordering give the
least equilibrium through Lemma~\ref{lem:scalar-fixed-point}. For the
upper bound, write \(Q\) for the system quorum time. Each validator sends at most \(mN_b(Q)\) requests before \(Q\). Jensen's inequality for the concave function
\(K_b\), together with \(\bar Q\ge d_0\), gives
\(\theta_{\mathrm{stab}}(b)\). For periodic retries, counting unresolved
peers before quorum gives \(\Phi_\theta(\ell)\ge c_{n,m,q}/\theta\)
uniformly in load. For general backoff, all peers remain unresolved
before \(d_0\), and the number of attempts in that interval diverges as
\(\theta\downarrow0\). The maximum-load mean quorum time provides a
uniform bound on the denominator, proving \(\theta_c(b)>0\).
Full proofs are in Appendix~\ref{app:congestion-proofs}.

\begin{corollary}[A finite boundary in the presence of loss]\label{cor:finite-boundary-loss}
Under the assumptions of Theorem~\ref{thm:congestion-collapse}, if
\(p_{\ell_0}<1\) for some \(0<\ell_0<L_{\max}\), then
\(\theta_c(b)<\infty\), including when \(L_{\max}\le m/d_0\).
\end{corollary}

This conclusion can rely on long rounds after failed initial requests. An unsaturated equilibrium therefore needs a separate latency assessment. Saturation means that generated request traffic meets or exceeds the chosen budget; it does not mean that quorum progress stops. The equilibrium theorem alone does not predict a protocol failure.

\begin{remark}[Minimum RTT]\label{rem:min-rtt}
The minimum-RTT condition is realized by any \emph{shifted} delay law \(\tau=d_0+W_\ell\) with nonnegative jitter \(W_\ell\), where \(d_0>0\) is a lower bound on reply time. The proof of Theorem~\ref{thm:congestion-collapse} uses this floor to bound the mean quorum time from below and to count requests sent before any reply can arrive.
\end{remark}

\begin{remark}[Tightness and the $b>1$ asymmetry]\label{rem:exp-lower-bound}
For periodic retries, the ratio of the upper bound to the lower bound is
\[
  \frac{\theta_{\mathrm{stab}}(1)}{c_{n,m,q}/L_{\max}}
  =\frac{m/c_{n,m,q}}{1-m/(L_{\max}d_0)}.
\]
In the BFT scaling, \(m/c_{n,m,q}\to9\). Thus the bounds agree up to a
constant factor when \(L_{\max}\ge(1+\varepsilon)m/d_0\) for some fixed
\(\varepsilon>0\); their ratio can grow without bound as the cap
approaches \(m/d_0\). The quantity \(m/d_0\) is an upper bound on the
rate contributed by the initial requests, rather than a lower bound on
the realized request rate. For \(b>1\), the theorem proves positivity
of the boundary but gives no matching explicit lower bound: the number
of attempts per unit time decreases as a round grows longer.
\end{remark}

\paragraph*{Quorum time and equilibrium saturation.}
The one-shot quorum scale \(t_\star\) and the critical retry timeout
\(\theta_c(b)\) answer different questions. The first describes waiting
under a fixed reply law; the second separates capped and uncapped least
equilibria in the load-response model. Neither comparison alone establishes
stability of a network queue. Appendix~\ref{app:tuning} discusses a
quorum-by-timeout condition and the choice of timeout at equilibrium.

\section{Tuning Recipe: From Telemetry to Timeouts}\label{sec:recipe}

Sections~\ref{sec:broadcast-result}--\ref{sec:critical-timeout} give two reasons to wait before retrying. First, the quorum waiting time provides a reference for choosing the timeout: retrying much earlier may add traffic before the original requests have had enough time to produce a quorum. Second, retries increase network load. When \(L_{\max}>m/d_0\), Theorem~\ref{thm:congestion-collapse} gives a sufficient timeout above which every equilibrium lies below the request-rate budget. We now examine how measurements can inform this choice. The inter-advance intervals come from an operational blockchain mainnet whose consensus implementation organizes blocks in a directed acyclic graph (DAG). Validators advance by collecting replies from sufficiently many other validators. The STC models this waiting time; processing and protocol waiting rules also contribute to the measured advancement intervals.

We first examine advancement intervals in production and one-way delay histograms from a single validator, and assess how these delays can inform an approximation of \(D\). We then run the production code in a controlled Docker network, with explicit control over packet loss and latency, to study how delay variability affects advancement. Finally, we calculate a retry timeout and compare it with the implementation's timing rules. Numerical STC experiments assess how accurately the fixed-point model predicts retry-induced load.

\subsection{From the theory to measurable quantities}\label{sec:recipe-inputs}

Applying the quorum waiting-time result requires the reply probability \(p\) and the RTT distribution \(D\), together with the quorum size and number of eligible peers. Applying the network-load bound additionally requires a minimum RTT \(d_0\) and a load cap \(L_{\max}\).

We use one-way delay histograms between validators and production measurements of the intervals between successive advancements. We use the delay measurements to construct an approximation of \(D\). They do not directly measure request RTTs or determine \(p\), \(d_0\), or \(L_{\max}\); these quantities must therefore be specified separately in the timeout calculation.

\subsection{Measurements and timing rules}\label{sec:deployment-evidence}

\paragraph*{Delay measurements.}
We use one-way delay histograms from one source validator to \(61\) peers to fit a delay distribution. These measurements record one-way message delays on streaming connections. They provide the delay inputs for the RTT approximation of \(D\) in Section~\ref{sec:recipe-applied}. The histograms contain observed delays but no counts of failed request attempts, so they do not estimate the reply probability \(p\). We increased the histogram resolution for this study; the cost of collecting and storing these data limited the measurement window.

The delays differ substantially between peers. For each peer, let \(q_{50}\) and \(q_{90}\) be the median and 90th percentile of its one-way delay. Across peers, the median of \(q_{50}\) is \(15.2\)ms, while its 10th and 90th percentiles are \(4.5\) and \(115.3\)ms. The corresponding percentiles of the peer \(q_{90}\) values are \(6.75\) and \(115.3\)ms. A common delay law is therefore a simplifying approximation; Appendix~\ref{app:broadcast-hetero} gives the extension to peer-specific laws.

\paragraph*{Fitting a delay distribution.}
We fit lognormal, gamma, and exponential distributions separately to each peer histogram. The likelihood uses the probability of each recorded bucket, since the data locate delays within intervals rather than report individual samples~\cite{Turnbull1976,GentlemanGeyer1994}. Akaike's information criterion (AIC) compares the fits while accounting for their numbers of parameters~\cite{Akaike1974}. Lognormal gives the lowest AIC for \(40/61\) peers, gamma for \(21/61\), and exponential for none. These results support using lognormal for the worked example while also showing that one distribution does not describe all peers equally well.

\begin{figure}[htbp]
  \centering
  \includegraphics[width=0.8\linewidth]{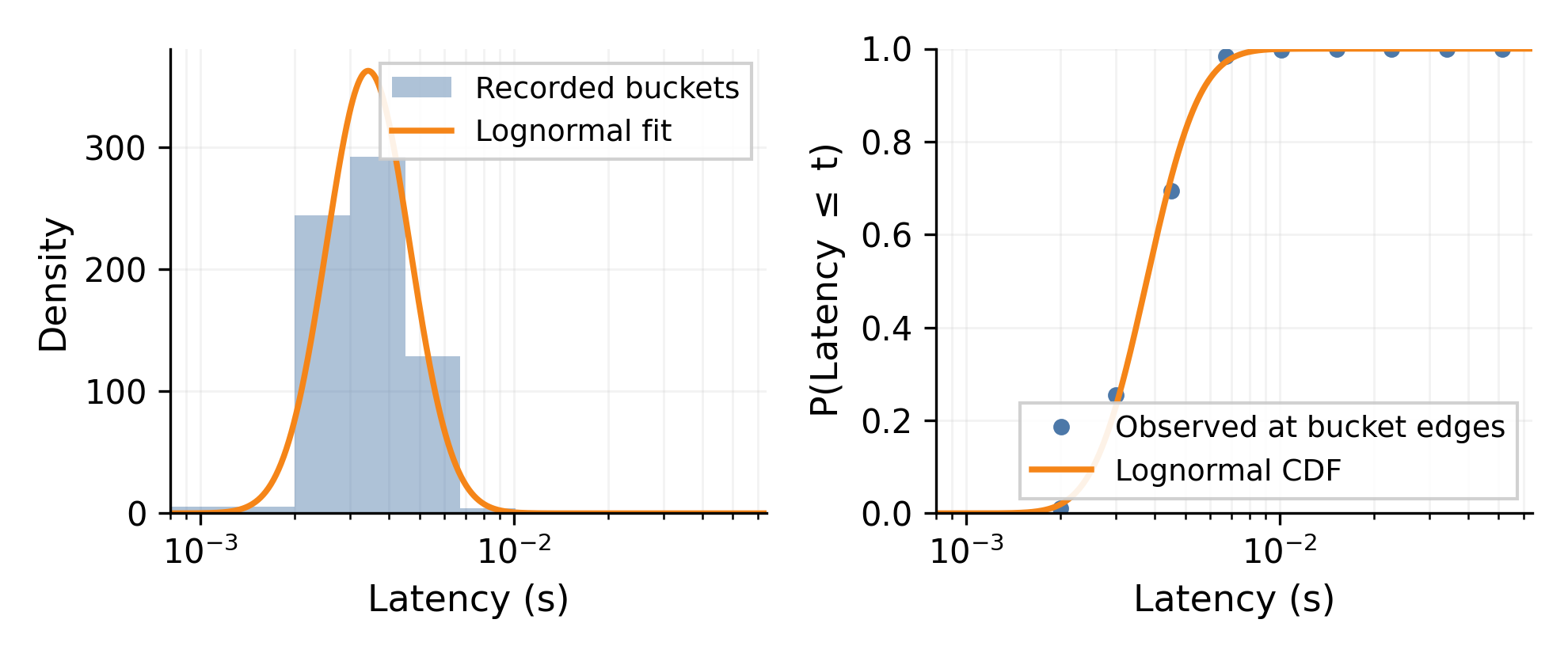}
  \caption[One-way latency fit]{One-way streaming delays for an anonymized source--peer pair. Left: density averaged within each recorded bucket and a fitted lognormal density. Right: observed cumulative probabilities at bucket edges and the fitted CDF. The range covers all populated buckets; the bucket-edge KS distance is approximately \(0.026\).}
  \Description{A bucketed one-way latency histogram and fitted lognormal density, with cumulative probability markers at recorded bucket edges and a fitted curve.}
  \label{fig:peer-fit}
\end{figure}

Figure~\ref{fig:peer-fit} shows a lognormal fit for one source--peer pair. Its nine populated finite buckets give a Kolmogorov--Smirnov (KS) distance of approximately \(0.026\), calculated as the largest absolute difference between observed and fitted cumulative probabilities at the bucket edges~\cite{Kolmogorov1933,Smirnov1948}. The counts do not resolve variation inside a bucket; the smooth curves represent the fitted model. The plotted pair illustrates the fitting method and differs from the median peer used in the timeout calculation. These fits estimate marginal delay distributions; independence across peers and attempts remains a modeling assumption.

\paragraph*{Round advancement in production.}
We next examine how validators advance under the implementation's timing rules. The implementation enforces a \(50\)ms minimum interval between successive proposals, allowing time for peers' messages to arrive before the next proposal. We call the time between successive proposal/round advancements of one validator an \emph{inter-advance interval}. It includes quorum waiting, processing, and protocol waiting. The telemetry reports mean intervals over \(15\)-second windows.

\begin{figure}[htbp]
  \centering
  \includegraphics[width=0.8\linewidth]{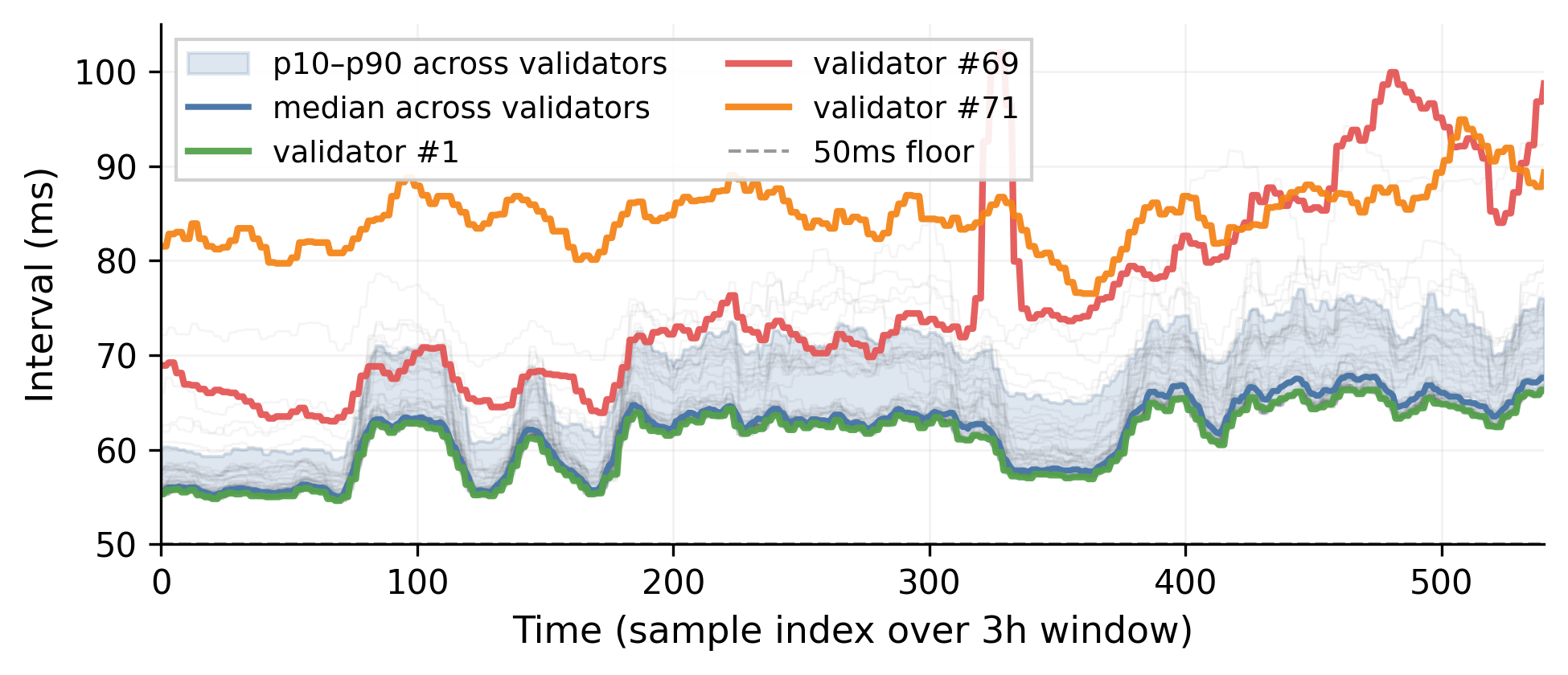}
  \caption[Production inter-advance intervals]{Production mean inter-advance intervals over three hours. Light curves show individual validators, the thick blue curve shows their median, and the shaded band spans the 10th--90th percentiles. Three validators are highlighted in color. The dashed line is the configured \(50\)ms minimum proposal interval.}
  \Description{Time series of mean advancement intervals, with a median varying approximately from 55 to 68 milliseconds and larger intervals for some validators.}
  \label{fig:block-interval-spaghetti}
\end{figure}

Figure~\ref{fig:block-interval-spaghetti} shows a three-hour production window. Across validators, the median varies roughly between \(55\) and \(68\)ms, while some validators take substantially longer. The delay fits describe communication times, while these intervals show the combined effect of communication, processing, and protocol waiting on advancement.

\paragraph*{Stream reconnection and backoff.}
Stream recovery uses a separate timer. If a stream breaks, the implementation makes three immediate reconnection attempts. Further attempts use backoff, starting at \(100\)ms and multiplying the waiting interval by \(1.2\) after each attempt, up to a maximum of \(10\)s. The \(50\)ms proposal interval allows time for quorum formation; reconnection backoff spaces repeated communication attempts after a failure. These rules illustrate the two timing considerations that motivate the analysis. The STC models quorum collection and retries for missing replies, whereas the production policy reconnects streams and includes immediate attempts and a backoff cap.

\subsection{Controlled jitter experiment}\label{sec:jitter-sweep}

\paragraph*{Setup.}
To examine how delay variability affects advancement, we run the production code in a controlled Docker network of ten validators. A quorum contains seven validators. All validators remain honest and online, and packet loss is set to zero. The protocol, topology, and workload remain fixed; a client submits \(100\) transactions per second throughout.

Linux \texttt{netem} controls the delay on each directed validator link. Every \(60\) seconds, we resample the links' base delays from a lognormal law with mean \(20\)ms and log-scale standard deviation \(\sigma\in\{0.2,0.4,\ldots,1.4\}\). Each value of \(\sigma\) is used for a ten-minute phase. Increasing \(\sigma\) changes the spread of the sampled base delays while keeping the sampling mean fixed. An additional \(5\)ms \texttt{netem} jitter setting remains fixed throughout the sweep. We record each validator's \(15\)-second mean inter-advance interval every \(15\) seconds, excluding the first \(30\) and last \(60\) seconds of each phase. This leaves \(34\) samples per validator per phase, except in the first phase, where recording starts later.

\begin{figure}[htbp]
  \centering
  \includegraphics[width=0.8\linewidth]{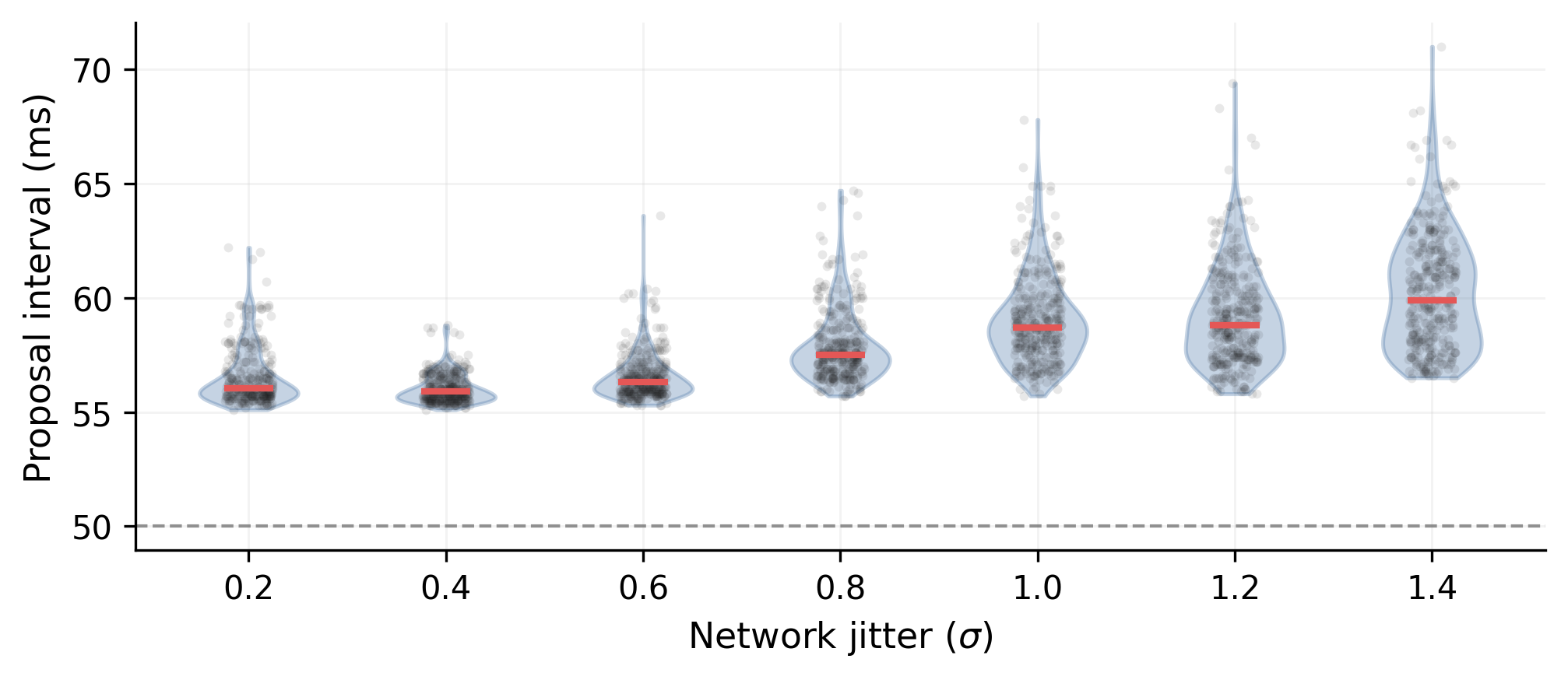}
  \caption[Controlled jitter experiment]{Inter-advance interval averages in the controlled Docker experiment. Each violin shows the recorded \(15\)-second averages for one \(\sigma\); dots are observations and red bars are medians. The dashed line marks the \(50\)ms minimum proposal interval. Numerical summaries use all retained observations.}
  \Description{Distributions of recorded 15-second mean proposal intervals at seven jitter settings, with an overall median increase from approximately 56 to 60 milliseconds.}
  \label{fig:block-interval-jitter}
\end{figure}

\paragraph*{Observed advancement.}
Figure~\ref{fig:block-interval-jitter} shows an overall increase in the recorded mean intervals as delay variability increases, with some variation between adjacent phases. From \(\sigma=0.2\) to \(1.4\), the median rises from \(56.05\) to \(59.9\)ms and the 90th percentile from \(58.2\) to \(63.3\)ms. The experiment thus shows a modest increase in advancement times under the tested conditions.

\subsection{From telemetry to a timeout}\label{sec:recipe-applied}

We first calculate a reference timeout from the measured delay distribution. For the fully eligible BFT case with \(\hat p>2/3\), the large-system quorum waiting scale is
\begin{equation}\label{eq:recipe-quantile}
  \hat t_\star=\hat D^{-1}\!\left(\frac{2}{3\hat p}\right).
\end{equation}
Among the \(61\) peers in the delay dataset, we select the peer with the median-ranked one-way delay. Its fitted lognormal distribution has log-mean \(-4.187\) (delays in seconds) and log-standard deviation \(0.147\), giving a median of approximately \(15.2\)ms. Approximating RTT by twice this delay gives median \(30.4\)ms and the same log-standard deviation. This doubling is an illustrative approximation that neglects additional request processing. For an illustrative model configuration \(n=61\), \(m=60\), \(q=h=41\), with all peers eligible, we assume \(\hat p=1\). These inputs give \(\hat t_\star\approx32.4\)ms. A \(20\%\) allowance gives a delay-based reference timeout of \(1.2\hat t_\star\approx38.8\)ms, or approximately \(39\)ms.

To include the request-rate budget, a minimum RTT \(d_0\) and a budget \(L_{\max}\) must also be specified. Under the assumptions of Theorem~\ref{thm:congestion-collapse}, when \(L_{\max}>m/d_0\), the sufficient bound \(\hat\theta_{\mathrm{stab}}(b)\) from~\eqref{eq:theta-c-bounds} gives the combined rule
\begin{equation}\label{eq:recipe-timeout}
  \theta\ge\hat\theta_{\mathrm{rec}}(b)
  :=(1+\delta)\max\{\hat t_\star,\hat\theta_{\mathrm{stab}}(b)\},
  \qquad\delta>0.
\end{equation}
The delay histograms establish neither a hard RTT floor nor a request-rate budget, so they do not support a numerical evaluation of this capacity bound. The \(39\)ms value concerns retries for missing peer replies; it does not prescribe a change to the production proposal interval or stream-reconnection policy. Appendix~\ref{app:recipe-sensitivity} illustrates the combined rule using hypothetical capacity inputs.

\FloatBarrier
\section{Agent-based experiments}\label{sec:experiments}

We simulate the STC round-advancement rule in a network of \(n\) validators. At round entry, each validator requests replies from its \(n-1\) peers and counts itself toward the quorum. It counts at most one reply per peer and stops collecting when \(q-1\) distinct peers have replied. Requests to peers whose replies are still missing are repeated according to the timeout \(\theta\) and backoff base \(b\), without a retry-count cutoff. A reply from an earlier attempt remains usable while the validator is collecting replies for that round.

The simulator processes requests, replies, and retry timers in chronological order. The first setting compares predicted quorum times and request counts with simulation measurements under independent attempt failures and delays (Figure~\ref{fig:agent-frozen}). The second uses load-dependent attempt failures to compare measured request rates with equilibrium predictions near the critical timeout (Figure~\ref{fig:agent-feedback}) and test the explicit timeout bounds (Figure~\ref{fig:agent-bounds}). In both settings, all validators start collecting replies for the same round at the same time. Once \(h\) validators have obtained their quorum, the phase ends and all validators start the next phase together. In the third setting, each validator starts its next round when it obtains its own quorum. A peer can reply only once it has reached the requested round, so eligibility changes as validators advance. This setting examines the resulting inter-advance intervals (Section~\ref{sec:round-advancement}).

\paragraph*{Simulation parameters and measurements.}
All validators are honest. We use \(n=3f+1\) validators, with local and system quorum thresholds \(q=h=2f+1\). For each request attempt, we independently sample a propagation RTT of \(5\mathrm{ms}+\exp(Z)\), where \(Z\sim\mathcal N(\log(0.055),0.5^2)\), with times expressed in seconds. This distribution has a \(5\)ms lower bound and a \(60\)ms median. Network sizes, failure probabilities, and retry parameters are specified below for each experiment.

Each configuration is simulated in \(30\) independent runs. We report averages across runs, with pointwise \(95\%\) Student \(t\) confidence intervals. Run lengths and measurement windows are specified separately for the three settings.

\subsection{Independent replies}

We test the predicted mean time until a system quorum advances (Theorem~\ref{thm:system-quorum-time}) and the mean request count per validator (Proposition~\ref{prop:system-messages-general}). All peers are eligible to reply throughout each phase. Request attempts succeed independently with probability \(p=0.8\), and successful attempts have independent RTTs drawn from the distribution specified above. There are no transmission queues.

All validators start each phase together. A validator stops sending requests when it obtains its local quorum; requests from the remaining validators stop when \(h\) validators have obtained their quorum. We record the elapsed time to this system quorum and the total number of requests generated during the phase, divided by \(n\). We fix \(\theta=20\)ms and vary \(n\in\{10,31,61,100\}\) and \(b\in\{1,2,4\}\). Each of the \(30\) independent runs completes \(100\) phases, giving \(3000\) phase samples per configuration. We average the measurements within each run, then calculate means and confidence intervals across runs.

\begin{figure}[htbp]
  \centering
  \includegraphics[width=0.8\linewidth]{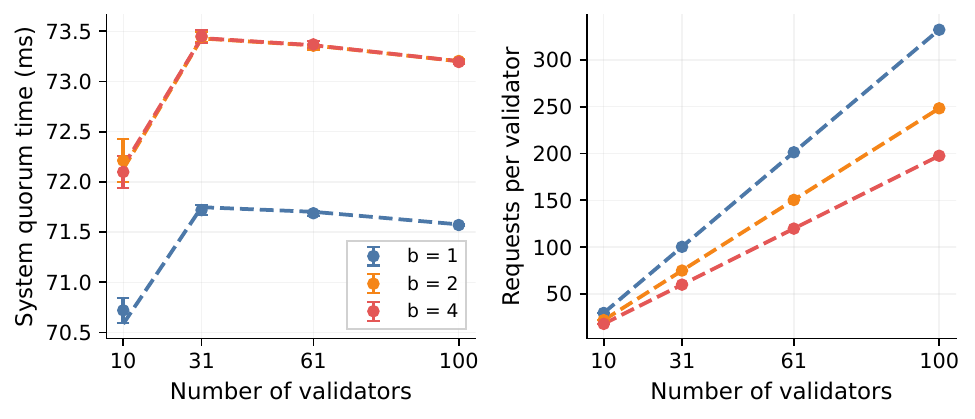}
  \caption[Independent-reply validation]{Independent-reply experiments at \(\theta=20\)ms and \(p=0.8\). Points and error bars show means over \(30\) independent runs and \(95\%\) confidence intervals; dashed lines show the theoretical predictions. Most intervals are smaller than the markers.}
  \Description{Two panels compare mean system quorum time and requests per validator with theoretical predictions as the number of validators increases, for backoff bases one, two, and four.}
  \label{fig:agent-frozen}
\end{figure}

Figure~\ref{fig:agent-frozen} shows close agreement with both predictions across all tested configurations. The largest relative differences between simulated and predicted means are \(0.191\%\) for system-quorum time and \(0.079\%\) for requests per validator. Periodic retries (\(b=1\)) obtain quorum sooner but generate more requests. Backoff bases \(2\) and \(4\) give nearly equal quorum times here, while base \(4\) generates fewer requests.

\subsection{Load-dependent losses}\label{sec:critical-timeout-residuals}

We assess how accurately the equilibrium model predicts request rates when reply losses respond to recently generated traffic. Comparing equilibrium predictions with event-driven simulations has precedent in networking: Bianchi~\cite{Bianchi2000} evaluates an analytical model of IEEE 802.11 backoff against protocol simulations. Le Boudec~\cite{LeBoudec2013Stationary} studies the additional conditions needed to justify fixed-point predictions of stationary behavior. Our experiment assesses the accuracy of the equilibrium prediction under a specified traffic-dependent loss rule. The theoretical calculation finds an equilibrium load equal to the resulting mean request rate, capped at \(L_{\max}\); the simulation instead updates success probabilities between phases using recent traffic.

We retain fully eligible phases in which all validators start together, with \(L_{\max}=3000\) requests/s/validator. Each run starts with all validators in the same round and no prior request traffic. At the start of each collection phase, we count requests generated during the preceding two seconds and divide by the window length and number of validators to obtain the load \(\ell\). We then set the attempt success probability to \(\exp(-\min\{\ell,L_{\max}\}/2500)\) and hold it fixed until the phase ends. Requests and retries generated during that phase contribute to subsequent load estimates. The cap limits the input to the success probability; generated traffic can exceed it.

Each run lasts \(20\) simulated seconds. We exclude the first \(10\) seconds from measurement while allowing the simulation to continue without resetting its state. For each run, the reported request rate counts all attempts generated during the final \(10\) seconds, including dropped attempts, divided by \(10\) seconds and the number of validators. We compare the average of these rates across the \(30\) independent runs with the static equilibrium prediction. We repeat every load-feedback configuration using \(40\)-second runs with the first \(20\) seconds excluded, and check two configurations using \(80\)-second runs with the first \(40\) seconds excluded. Each observation period has \(30\) independent runs. These checks assess sensitivity to the observation period.

\paragraph*{Comparison with the equilibrium prediction.}
We numerically solve the fixed-point equation for each timeout and backoff base, and compare the predicted request rate \(\Phi_{\theta,b}(\ell^\star)\) with the measured rate \(\widehat R\). Neither rate is clipped at \(L_{\max}\). The numerical calculation finds an equilibrium, but does not guarantee that no smaller equilibrium exists. Appendix~\ref{app:simulation-diagnostics} describes the numerical checks.

\begin{figure}[htbp]
  \centering
  \includegraphics[width=0.82\linewidth]{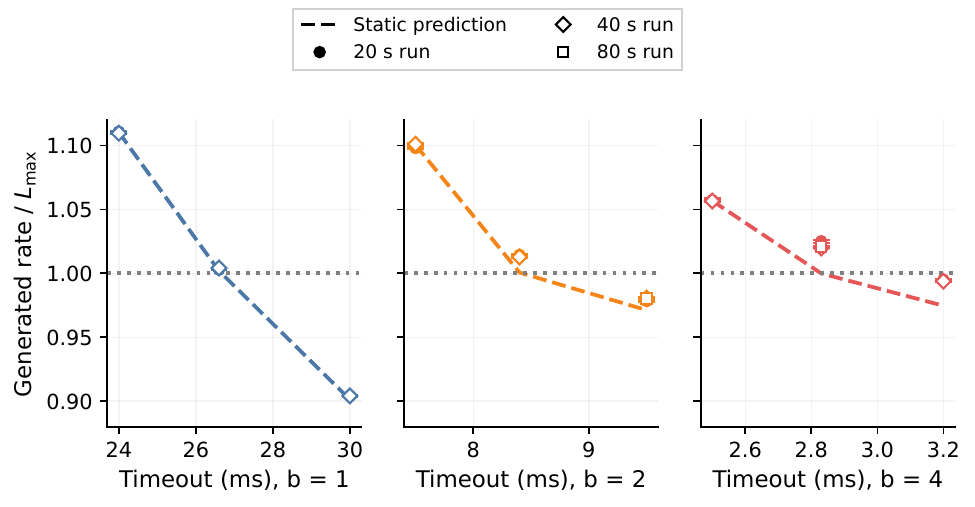}
  \caption[Request rates near the calculated boundaries]{Generated request rates near the calculated saturation boundaries for \(n=100\). Dashed lines connect static predictions at sampled timeouts. Filled circles, open diamonds, and open squares show means from \(20\)-, \(40\)-, and \(80\)-second runs, respectively, using the second half of each run for measurement. Every point averages \(30\) independent runs, with \(95\%\) confidence intervals. The \(80\)-second checks cover two configurations. The horizontal dotted line marks \(L_{\max}\); neither predictions nor measurements are clipped.}
  \Description{Three panels, one per backoff base, compare static and simulated uncapped request rates on both sides of the calculated saturation boundary.}
  \label{fig:agent-feedback}
\end{figure}

The equilibrium calculation assumes a constant load, while the simulation updates reply success probabilities from traffic generated during the preceding two seconds. The comparison therefore assesses how accurately the equilibrium prediction describes this feedback mechanism. For \(n=100\), Figure~\ref{fig:agent-feedback} compares predicted and measured request rates for timeouts on both sides of each calculated saturation threshold. Across the nine configurations in the \(20\)-second runs, the largest difference in mean request rate is \(2.52\%\) of \(L_{\max}\). Longer runs preserve the overall agreement, but a small difference near the predicted threshold can change whether traffic exceeds the budget.

For \(b=4\) and \(\theta=2.83\)ms, the prediction is just below \(3000\) requests/s/validator, while the \(80\)-second runs give \(3063\pm1\). The delayed feedback and variation in traffic may contribute to this difference; the present experiments do not isolate their effects. Selecting a timeout very close to the predicted threshold therefore requires allowing for the difference between constant-load theory and traffic-dependent simulation. Appendix~\ref{app:simulation-diagnostics} gives the numerical comparisons across observation periods.

\begin{figure}[htbp]
  \centering
  \includegraphics[width=0.7\linewidth]{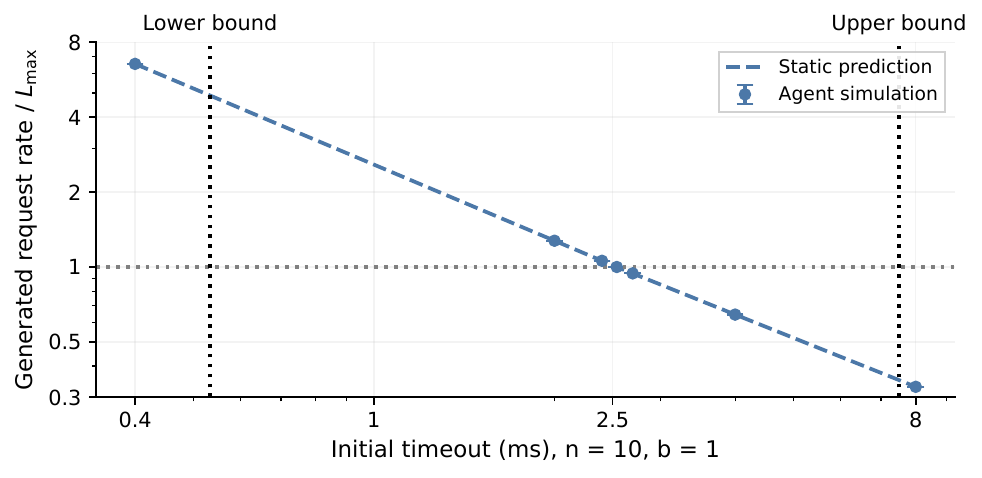}
  \caption[An experiment where both bounds apply]{Periodic retries with \(n=10\). Vertical dotted lines mark the theoretical lower and upper timeout bounds. Points show uncapped measured rates from \(30\) independent \(20\)-second runs, using the final \(10\) seconds for measurement, with \(95\%\) confidence intervals; the dashed line connects numerical predictions. Both axes are logarithmic.}
  \Description{The rate falls below the cap near 2.54 milliseconds, between theoretical bounds at 0.533 and 7.50 milliseconds.}
  \label{fig:agent-bounds}
\end{figure}

\paragraph*{Checking the explicit timeout bounds.}
For \(n=100\), the budget \(L_{\max}=3000\) is below \(m/d_0=19{,}800\) requests/s/validator. Corollary~\ref{cor:finite-boundary-loss} guarantees a finite critical timeout, but the explicit sufficient upper bounds require \(L_{\max}>m/d_0\). We therefore repeat the experiment with \(n=10\), for which \(m/d_0=1800<L_{\max}\). For periodic retries, the theoretical bounds give \(0.533\text{ms}\le\theta_c(1)\le7.50\text{ms}\), while the numerically calculated transition is \(2.54\)ms (Figure~\ref{fig:agent-bounds}). Measured traffic exceeds the budget at the tested timeout below the lower bound and falls below it at the tested timeout above the upper bound. Two additional configurations above the backoff upper bounds also give rates below the budget. These results are consistent with the predicted sufficient regions at the tested configurations; the bounds do not identify the precise transition.

\subsection{Round advancement with changing eligibility}\label{sec:round-advancement}

The preceding experiments start all validators together and hold eligibility fixed during collection. We now let each validator start its next round as soon as it obtains its own quorum. This introduces an interaction between validators: a request receives a reply only if the peer has reached the requested round when the request arrives. Otherwise, the attempt receives no reply and a later retry may succeed after the peer advances. Requests and replies from earlier rounds may remain in flight, but a validator counts only replies for its current round.

We retain the independent attempt failures and sampled RTTs of the first experiment, with \(p=0.8\), and use \(n=100\), \(q=h=67\). We vary \(\theta\in\{5,20,40\}\)ms and \(b\in\{1,2,4\}\). Each configuration has \(30\) independent runs lasting \(20\) simulated seconds, with measurements over the final \(10\) seconds. We record the intervals between successive round advances of each validator, the generated request rate, and the number of rounds reached by at least \(h\) validators. Inter-advance averages include intervals entirely within the measurement window and are computed within each run before averaging across runs.

\begin{figure}[htbp]
  \centering
  \includegraphics[width=0.75\linewidth]{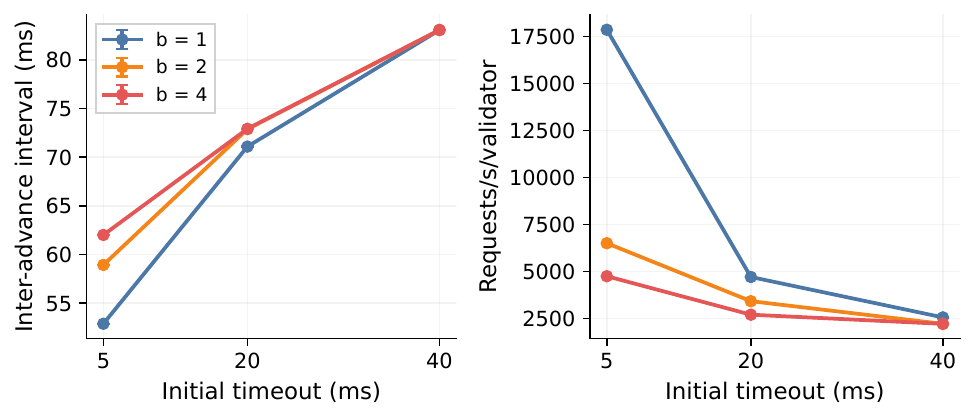}
  \caption[Round advancement with changing eligibility]{Mean intervals between a validator's successive round advances (left) and generated request rates (right), for \(n=100\), \(p=0.8\), and backoff bases \(b=1,2,4\). Each point averages \(30\) independent \(20\)-second runs, using the final \(10\) seconds for measurement. The \(95\%\) confidence intervals are smaller than the markers.}
  \Description{Two panels show mean inter-advance intervals and generated request rates at initial timeouts of 5, 20, and 40 milliseconds. Larger timeouts reduce request traffic and increase inter-advance intervals; the backoff bases give nearly equal intervals at 40 milliseconds.}
  \label{fig:agent-round-advancement}
\end{figure}

At \(\theta=20\)ms, increasing \(b\) from \(2\) to \(4\) changes the mean inter-advance interval from \(72.88\) to \(72.92\)ms while reducing requests from \(3430\) to \(2711\) requests/s/validator, a \(21\%\) reduction (Figure~\ref{fig:agent-round-advancement}). The second retry moves from \(60\) to \(100\)ms; all measured inter-advance intervals at these two configurations are below \(100\)ms. Across the nine configurations, the mean number of rounds reached by at least \(h\) validators during the final \(10\) seconds ranges from \(120\) to \(189\).

The formulas derived for fixed eligibility do not directly describe inter-advance intervals, because a peer's ability to reply now depends on its own progress. The next theoretical step is to characterize these intervals while accounting for the progress of peer validators.

\FloatBarrier
\section{Conclusion and Future Works}\label{sec:conclusion}

The Stochastic Threshold Clock connects peer reply distributions to quorum timing and retry traffic. The Quorum Quantile Law describes the waiting scale, while the Critical Timeout Theorem bounds the onset of equilibrium saturation under stated assumptions. Section~\ref{sec:recipe} turns these results into a conditional tuning procedure. The simulations support the timing and request-count formulas for finite systems, compare equilibrium predictions with measured retry traffic, and examine repeated round advancement with changing eligibility.

The next theoretical step is to characterize inter-advance intervals when peer eligibility evolves with round progress, as simulated in Section~\ref{sec:round-advancement}. Queues and resource limits can then be added to this model. More broadly, we aim to derive detailed quantitative results on how latency distributions, dependence, and retry feedback affect progress and communication load in distributed protocols. These results should connect explicit theoretical models to measurable behavior and guide practical design choices that support reliability and liveness in real implementations.

\paragraph*{Use of AI tools.}
We used Fable 5.1 and Astra 6.0 to assist with checking proofs and implementing the simulator. Codex assisted with revising simulation, numerical-analysis, and plotting scripts, executing experiment sweeps, and analyzing one-way delay histograms and simulation outputs. This included choosing run counts and observation windows, calculating confidence intervals, checking numerical fixed-point calculations, and comparing simulated request rates with theoretical predictions. Codex also assisted with locating and checking references. AI tools helped correct grammar and spelling and refine the manuscript's phrasing. The authors retain responsibility for the mathematical results, experimental decisions, and interpretation of the results.

\bibliography{references}

@article{Lamport78,
  author  = {Lamport, Leslie},
  title   = {Time, Clocks, and the Ordering of Events in a Distributed System},
  journal = {Communications of the ACM},
  volume  = {21},
  number  = {7},
  pages   = {558--565},
  year    = {1978},
  doi     = {10.1145/359545.359563}
}

@article{LamportBGP,
  author  = {Lamport, Leslie and Shostak, Robert and Pease, Marshall},
  title   = {The {Byzantine} Generals Problem},
  journal = {ACM Transactions on Programming Languages and Systems},
  volume  = {4},
  number  = {3},
  pages   = {382--401},
  year    = {1982},
  doi     = {10.1145/357172.357176}
}

@inproceedings{CastroLiskov99,
  author    = {Castro, Miguel and Liskov, Barbara},
  title     = {Practical {Byzantine} Fault Tolerance},
  booktitle = {Proceedings of the 3rd USENIX Symposium on Operating Systems Design and Implementation (OSDI)},
  pages     = {173--186},
  year      = {1999},
  publisher = {USENIX Association},
  address   = {Berkeley, CA, USA}
}

@inproceedings{YinHotStuff19,
  author    = {Yin, Maofan and Malkhi, Dahlia and Reiter, Michael K. and Gueta, Guy Golan and Abraham, Ittai},
  title     = {{HotStuff}: {BFT} Consensus with Linearity and Responsiveness},
  booktitle = {Proceedings of the 38th ACM Symposium on Principles of Distributed Computing (PODC)},
  pages     = {347--356},
  year      = {2019},
  publisher = {Association for Computing Machinery},
  address   = {New York, NY, USA},
  doi       = {10.1145/3293611.3331591}
}

@article{DLS88,
  author  = {Dwork, Cynthia and Lynch, Nancy and Stockmeyer, Larry},
  title   = {Consensus in the Presence of Partial Synchrony},
  journal = {Journal of the ACM},
  volume  = {35},
  number  = {2},
  pages   = {288--323},
  year    = {1988},
  doi     = {10.1145/42282.42283}
}

@inproceedings{Pipes2025,
  author        = {Lewis-Pye, Andrew and Nayak, Kartik and Shrestha, Nibesh},
  title         = {The {Pipes} Model for Latency and Throughput Analysis},
  booktitle     = {2026 IEEE Symposium on Security and Privacy (SP)},
  pages         = {1970--1988},
  year          = {2026},
  doi           = {10.1109/SP63933.2026.00255},
  url           = {https://eprint.iacr.org/2025/1116}
}

@inproceedings{SBFT19,
  author    = {Gueta, Guy Golan and Abraham, Ittai and Grossman, Shelly and Malkhi, Dahlia and Pinkas, Benny and Reiter, Michael K. and Seredinschi, Dragos-Adrian and Tamir, Orr and Tomescu, Alin},
  title     = {{SBFT}: A Scalable and Decentralized Trust Infrastructure},
  booktitle = {Proceedings of the 49th IEEE/IFIP International Conference on Dependable Systems and Networks (DSN)},
  pages     = {568--580},
  year      = {2019},
  publisher = {IEEE},
  address   = {Piscataway, NJ, USA},
  doi       = {10.1109/DSN.2019.00063}
}

@mastersthesis{TendermintThesis16,
  author = {Buchman, Ethan},
  title  = {{Tendermint}: {Byzantine} Fault Tolerance in the Age of Blockchains},
  school = {University of Guelph},
  year   = {2016}
}

@misc{FordTLC2019,
  author       = {Ford, Bryan},
  title        = {{Threshold Logical Clocks} for Asynchronous Distributed Coordination and Consensus},
  howpublished = {arXiv:1907.07010 [cs.DC]},
  year         = {2019},
  url          = {https://arxiv.org/abs/1907.07010}
}

@misc{QSC2020,
  author       = {Ford, Bryan and Jovanovic, Philipp and Syta, Ewa},
  title        = {{Que Sera Consensus}: Simple Asynchronous Agreement with Private Coins and {Threshold Logical Clocks}},
  howpublished = {arXiv:2003.02291 [cs.DC]},
  year         = {2020},
  url          = {https://arxiv.org/abs/2003.02291}
}

@inproceedings{QuePaxa2023,
  author    = {Tennage, Pasindu and Basescu, Cristina and Kokoris-Kogias, Lefteris and Syta, Ewa and Jovanovic, Philipp and Estrada-Galinanes, Vero and Ford, Bryan},
  title     = {{QuePaxa}: Escaping the tyranny of timeouts in consensus},
  booktitle = {Proceedings of the 29th Symposium on Operating Systems Principles},
  series    = {SOSP '23},
  pages     = {281--297},
  year      = {2023},
  publisher = {Association for Computing Machinery},
  address   = {New York, NY, USA},
  isbn      = {9798400702297},
  doi       = {10.1145/3600006.3613150},
  url       = {https://doi.org/10.1145/3600006.3613150}
}

@misc{RFC6298,
  author       = {Paxson, Vern and Allman, Mark and Chu, Jerry and Sargent, Matt},
  title        = {Computing {TCP}'s Retransmission Timer},
  howpublished = {RFC 6298},
  institution  = {RFC Editor},
  year         = {2011},
  doi          = {10.17487/RFC6298},
  url          = {https://www.rfc-editor.org/rfc/rfc6298}
}

@article{Turnbull1976,
  author  = {Turnbull, Bruce W.},
  title   = {The Empirical Distribution Function with Arbitrarily Grouped, Censored and Truncated Data},
  journal = {Journal of the Royal Statistical Society: Series B (Methodological)},
  volume  = {38},
  number  = {3},
  pages   = {290--295},
  year    = {1976}
}

@article{GentlemanGeyer1994,
  author  = {Gentleman, Robert and Geyer, Charles J.},
  title   = {Maximum Likelihood for Interval Censored Data: Consistency and Computation},
  journal = {Biometrika},
  volume  = {81},
  number  = {3},
  pages   = {618--623},
  year    = {1994}
}

@article{Akaike1974,
  author  = {Akaike, Hirotugu},
  title   = {A New Look at the Statistical Model Identification},
  journal = {IEEE Transactions on Automatic Control},
  volume  = {19},
  number  = {6},
  pages   = {716--723},
  year    = {1974}
}

@article{Kolmogorov1933,
  author  = {Kolmogorov, Andrey},
  title   = {Sulla Determinazione Empirica di una Legge di Distribuzione},
  journal = {Giornale dell'Istituto Italiano degli Attuari},
  volume  = {4},
  pages   = {83--91},
  year    = {1933}
}

@article{Smirnov1948,
  author  = {Smirnov, Nikolai},
  title   = {Table for Estimating the Goodness of Fit of Empirical Distributions},
  journal = {The Annals of Mathematical Statistics},
  volume  = {19},
  number  = {2},
  pages   = {279--281},
  year    = {1948}
}

@inproceedings{Bolot93,
  author    = {Bolot, Jean-Christophe},
  title     = {End-to-End Packet Delay and Loss Behavior in the {Internet}},
  booktitle = {Proceedings of the Conference on Applications, Technologies, Architectures, and Protocols for Computer Communication (SIGCOMM)},
  pages     = {289--298},
  year      = {1993},
  publisher = {Association for Computing Machinery},
  address   = {New York, NY, USA},
  doi       = {10.1145/167954.166265}
}

@inproceedings{Paxson97Dynamics,
  author    = {Paxson, Vern},
  title     = {End-to-End {Internet} Packet Dynamics},
  booktitle = {Proceedings of the Conference on Applications, Technologies, Architectures, and Protocols for Computer Communication (SIGCOMM)},
  pages     = {139--152},
  year      = {1997},
  publisher = {Association for Computing Machinery},
  address   = {New York, NY, USA},
  doi       = {10.1145/263105.263155}
}

@article{DolevWelch2004,
  author = {Dolev, Shlomi and Welch, Jennifer L.},
  title = {Self-Stabilizing Clock Synchronization in the Presence of {Byzantine} Faults},
  journal = {Journal of the ACM},
  volume = {51},
  number = {5},
  pages = {780--799},
  year = {2004},
  doi = {10.1145/1017460.1017463}
}

@article{LenzenRybicki2019,
  author = {Lenzen, Christoph and Rybicki, Joel},
  title = {Self-Stabilising {Byzantine} Clock Synchronisation Is Almost as Easy as Consensus},
  journal = {Journal of the ACM},
  volume = {66},
  number = {5},
  pages = {32:1--32:56},
  year = {2019},
  doi = {10.1145/3339471}
}

@inproceedings{CharronBostPenet2023,
  author = {Charron-Bost, Bernadette and Penet de Monterno, Louis},
  title = {Self-Stabilizing Clock Synchronization in Probabilistic Networks},
  booktitle = {37th International Symposium on Distributed Computing (DISC 2023)},
  series = {Leibniz International Proceedings in Informatics (LIPIcs)},
  volume = {281},
  pages = {12:1--12:18},
  publisher = {Schloss Dagstuhl -- Leibniz-Zentrum f{\"u}r Informatik},
  year = {2023},
  doi = {10.4230/LIPIcs.DISC.2023.12}
}

@inproceedings{BastideGiakkoupisSaribekyan2021,
  author = {Bastide, Paul and Giakkoupis, George and Saribekyan, Hayk},
  title = {Self-Stabilizing Clock Synchronization with 1-bit Messages},
  booktitle = {Proceedings of the 2021 ACM-SIAM Symposium on Discrete Algorithms (SODA)},
  pages = {2154--2173},
  publisher = {SIAM},
  year = {2021},
  doi = {10.1137/1.9781611976465.129}
}

@article{DolevCounting2016,
  author = {Dolev, Danny and Heljanko, Keijo and J{\"a}rvisalo, Matti and Korhonen, Janne H. and Lenzen, Christoph and Rybicki, Joel and Suomela, Jukka and Wieringa, Siert},
  title = {Synchronous Counting and Computational Algorithm Design},
  journal = {Journal of Computer and System Sciences},
  volume = {82},
  number = {2},
  pages = {310--332},
  year = {2016},
  doi = {10.1016/j.jcss.2015.09.002}
}

@article{DolevTick2014,
  author = {Dolev, Danny and F{\"u}gger, Matthias and Schmid, Ulrich and Lenzen, Christoph},
  title = {Fault-tolerant Algorithms for Tick-generation in Asynchronous Logic: Robust Pulse Generation},
  journal = {Journal of the ACM},
  volume = {61},
  number = {5},
  pages = {30:1--30:74},
  year = {2014},
  doi = {10.1145/2560561}
}

@inproceedings{BerenbrinkPhase2022,
  author = {Berenbrink, Petra and Biermeier, Felix and Hahn, Christopher and Kaaser, Dominik},
  title = {Loosely-Stabilizing Phase Clocks and the Adaptive Majority Problem},
  booktitle = {1st Symposium on Algorithmic Foundations of Dynamic Networks (SAND 2022)},
  series = {Leibniz International Proceedings in Informatics (LIPIcs)},
  volume = {221},
  pages = {7:1--7:17},
  publisher = {Schloss Dagstuhl -- Leibniz-Zentrum f{\"u}r Informatik},
  year = {2022},
  doi = {10.4230/LIPIcs.SAND.2022.7}
}

@article{Aspnes2021,
  author = {Aspnes, James},
  title = {Clocked Population Protocols},
  journal = {Journal of Computer and System Sciences},
  volume = {121},
  pages = {34--48},
  year = {2021},
  doi = {10.1016/j.jcss.2021.05.001}
}

@article{AngluinAspnesEisenstatRuppert2007,
  author = {Angluin, Dana and Aspnes, James and Eisenstat, David and Ruppert, Eric},
  title = {The Computational Power of Population Protocols},
  journal = {Distributed Computing},
  volume = {20},
  number = {4},
  pages = {279--304},
  year = {2007},
  doi = {10.1007/s00446-007-0040-2}
}

@article{BenderFinemanGilbertYoung2019,
  author  = {Bender, Michael A. and Fineman, Jeremy T. and Gilbert, Seth and Young, Maxwell},
  title   = {Scaling Exponential Backoff: Constant Throughput, Polylogarithmic Channel-Access Attempts, and Robustness},
  journal = {Journal of the ACM},
  volume  = {66},
  number  = {1},
  pages   = {6:1--6:33},
  year    = {2019},
  doi     = {10.1145/3276769},
  url     = {https://doi.org/10.1145/3276769}
}

@article{Aldous1987,
  author  = {Aldous, David J.},
  title   = {Ultimate Instability of Exponential Back-Off Protocol for Acknowledgment-Based Transmission Control of Random Access Communication Channels},
  journal = {IEEE Transactions on Information Theory},
  volume  = {33},
  number  = {2},
  pages   = {219--223},
  year    = {1987},
  doi     = {10.1109/TIT.1987.1057295},
  url     = {https://doi.org/10.1109/TIT.1987.1057295}
}

@article{GoodmanGreenbergMadrasMarch1988,
  author  = {Goodman, Jonathan and Greenberg, Albert G. and Madras, Neal and March, Peter},
  title   = {Stability of Binary Exponential Backoff},
  journal = {Journal of the ACM},
  volume  = {35},
  number  = {3},
  pages   = {579--602},
  year    = {1988},
  doi     = {10.1145/44483.44488},
  url     = {https://doi.org/10.1145/44483.44488}
}

@article{HastadLeightonRogoff1996,
  author  = {H{\aa}stad, Johan and Leighton, Tom and Rogoff, Brian},
  title   = {Analysis of Backoff Protocols for Multiple Access Channels},
  journal = {SIAM Journal on Computing},
  volume  = {25},
  number  = {4},
  pages   = {740--774},
  year    = {1996},
  doi     = {10.1137/S0097539792233828},
  url     = {https://doi.org/10.1137/S0097539792233828}
}

@article{GoldbergJerrumKannanPaterson2004,
  author  = {Goldberg, Leslie Ann and Jerrum, Mark and Kannan, Sampath and Paterson, Mike},
  title   = {A Bound on the Capacity of Backoff and Acknowledgment-Based Protocols},
  journal = {SIAM Journal on Computing},
  volume  = {33},
  number  = {2},
  pages   = {313--331},
  year    = {2004},
  doi     = {10.1137/S0097539700381851},
  url     = {https://doi.org/10.1137/S0097539700381851}
}

@article{KarnPartridge1991,
  author  = {Karn, Phil and Partridge, Craig},
  title   = {Improving Round-Trip Time Estimates in Reliable Transport Protocols},
  journal = {ACM Transactions on Computer Systems},
  volume  = {9},
  number  = {4},
  pages   = {364--373},
  year    = {1991},
  doi     = {10.1145/118544.118549},
  url     = {https://doi.org/10.1145/118544.118549}
}

@inproceedings{Jacobson1988,
  author    = {Jacobson, Van},
  title     = {Congestion Avoidance and Control},
  booktitle = {Proceedings of the ACM SIGCOMM Conference on Communications Architectures and Protocols},
  pages     = {314--329},
  year      = {1988},
  publisher = {ACM},
  doi       = {10.1145/52324.52356},
  url       = {https://doi.org/10.1145/52324.52356}
}

@inproceedings{HabibiEtAl2024,
  author    = {Habibi, Farzad and Lorido-Botran, Tania and Showail, Ahmad and Sturman, Daniel C. and Nawab, Faisal},
  title     = {{MSF-Model}: Queuing-Based Analysis and Prediction of Metastable Failures in Replicated Storage Systems},
  booktitle = {43rd IEEE International Symposium on Reliable Distributed Systems (SRDS)},
  pages     = {12--22},
  year      = {2024},
  publisher = {IEEE},
  doi       = {10.1109/SRDS64841.2024.00013},
  url       = {https://doi.org/10.1109/SRDS64841.2024.00013}
}

@inproceedings{BenderFinemanGilbertYoung2016,
  author = {Bender, Michael A. and Fineman, Jeremy T. and Gilbert, Seth and Young, Maxwell},
  title = {How to Scale Exponential Backoff: Constant Throughput, Polylog Access Attempts, and Robustness},
  booktitle = {Proceedings of the Twenty-Seventh Annual ACM-SIAM Symposium on Discrete Algorithms (SODA)},
  pages = {636--654},
  publisher = {SIAM},
  year = {2016},
  doi = {10.1137/1.9781611974331.ch47}
}

@article{Bianchi2000,
  author  = {Bianchi, Giuseppe},
  title   = {Performance Analysis of the {IEEE} 802.11 Distributed Coordination Function},
  journal = {IEEE Journal on Selected Areas in Communications},
  volume  = {18},
  number  = {3},
  pages   = {535--547},
  year    = {2000},
  doi     = {10.1109/49.840210},
  url     = {https://doi.org/10.1109/49.840210}
}

@article{LeBoudec2013Stationary,
  author  = {Le Boudec, Jean-Yves},
  title   = {The Stationary Behaviour of Fluid Limits of Reversible Processes Is Concentrated on Stationary Points},
  journal = {Networks and Heterogeneous Media},
  volume  = {8},
  number  = {2},
  pages   = {529--540},
  year    = {2013},
  doi     = {10.3934/nhm.2013.8.529},
  url     = {https://doi.org/10.3934/nhm.2013.8.529}
}

\bibliographystyle{plainnat}

\appendix

\section{Quorum Timing and Quantile Analysis}\label{app:appendix-micro}

\subsection{Lognormal RTT primer}\label{app:lognormal}
We record basic facts about lognormal RTTs for reference.

\paragraph*{Definition and quantiles.}
If \(Z\sim \mathcal N(\mu,\sigma^2)\) and \(X:=\exp(Z)\), then \(X\) is \emph{lognormal}, written \(X\sim \log\mathcal N(\mu,\sigma^2)\).
Its CDF is
\(
  F(x):=\mathbb P(X\le x)=\Phi_{\mathrm N}\!\bigl((\log x-\mu)/\sigma\bigr)
\)
for \(x>0\) and $\Phi_{\mathrm N}$ is the standard normal CDF. Hence the \(u\)-quantile is
\begin{equation}\label{eq:lognormal-quantile}
  F^{-1}(u)=\exp\!\bigl(\mu+\sigma\,\Phi_{\mathrm N}^{-1}(u)\bigr),\qquad u\in(0,1).
\end{equation}
In particular, the median is \(\mathrm{med}(X)=\exp(\mu)\), and the multiplicative spread of quantiles grows exponentially in \(\sigma\).

\paragraph*{Moments.}
The mean and variance are
\[
  \mathbb E[X]=\exp\!\Bigl(\mu+\frac{\sigma^2}{2}\Bigr),\qquad
  \mathrm{Var}(X)=\bigl(e^{\sigma^2}-1\bigr)e^{2\mu+\sigma^2}.
\]

\paragraph*{Tail behavior (``heavy tail'').}
The lognormal has no finite exponential moment: for every \(a>0\), \(\mathbb E[e^{aX}]=\infty\). Equivalently, its moment generating function does not exist in a neighborhood of the origin.
This is one common formalization of ``heavy-tailed'' behavior in performance modeling.

\subsection{Scope and limits of the lognormal model}\label{app:lognormal-scope}
The lognormal law gives explicit quantiles in Example~\ref{cor:lognormal-penalty}. The Quorum Quantile Law itself only requires the stated continuity and monotonicity assumptions on \(D\). Section~\ref{sec:deployment-evidence} compares fitted delay laws with one-way latencies and explains the limits of using those data as an RTT model.

\paragraph*{Application retries.}
The input \(D\) describes successful request/reply delays as observed by the application, including any recovery performed by the transport. Our retry timer schedules another application request while earlier attempts remain in flight. Independence of these attempts is an additional modeling assumption; it does not follow from fitting their marginal RTTs.

\paragraph*{Occasional large delays.}
Pauses, restarts, and routing changes may produce delays poorly described by a single lognormal fit. One can use a mixture \(D=(1-\varepsilon)D_{\mathrm{lognormal}}+\varepsilon D_{\mathrm{outlier}}\), where \(\varepsilon\in[0,1]\) is the outlier probability and \(D_{\mathrm{outlier}}\) is its conditional delay CDF. The same formulas apply if the mixture satisfies their assumptions. Its effect must be evaluated at the relevant quantile; there is no general guarantee that a small outlier probability has a small effect on quorum time.

\subsection{Proofs for One-Shot Quorum Timing}\label{app:main-proofs}

\paragraph*{Scope of this subsection.}
This subsection proves the broadcast results from Section~\ref{sec:broadcast-result}. Retry proofs are in Appendix~\ref{app:timeout-proofs}.

\begin{proof}[Proof of Proposition~\ref{prop:broadcast}]
For each \(j\in E\), define the random variable \(\xi_j\in[0,\infty]\) by \(\xi_j=\tau_j\) if \(j\) replies and \(\xi_j=+\infty\) otherwise. Under the stated assumptions, \(\{\xi_j\}_{j\in E}\) are i.i.d., and \(T_{\mathrm{br}}^{(m)}\) is exactly the \((q-1)\)-st smallest value among \(\{\xi_j\}_{j\in E}\), i.e., the \((q-1)\)-st order statistic.

Fix \(t\ge 0\). A peer \(j\in E\) contributes a reply by time \(t\) if and only if \(\xi_j\le t\), which occurs with probability \(\mathbb P(\xi_j\le t)=pD(t)\). Therefore the number of replies received by time \(t\),
\[
  Y(t):=\sum_{j\in E}\mathbf 1_{\{\xi_j\le t\}},
\]
is binomial with parameters \((m,pD(t))\). Since \(T_{\mathrm{br}}^{(m)}\le t\) if and only if \(Y(t)\ge q-1\), we obtain \eqref{eq:broadcast-cdf}.
\end{proof}

\paragraph*{Auxiliary identities for the broadcast model.}
In addition to \eqref{eq:broadcast-cdf}, we record two useful formulas.
\begin{proposition}[Auxiliary broadcast identities]\label{prop:broadcast-aux}
Under the assumptions of Proposition~\ref{prop:broadcast}, the probability that a quorum is never reached is
\begin{equation}\label{eq:broadcast-infty}
  \mathbb P\!\left(T_{\mathrm{br}}^{(m)}=+\infty\right)
  =\mathbb P\!\left(\mathrm{Bin}(m,p)\le q-2\right).
\end{equation}
Moreover, the truncated mean admits the integral representation
\begin{equation}\label{eq:broadcast-mean-trunc}
\begin{aligned}
  \mathbb E\!\left[T_{\mathrm{br}}^{(m)}\mathbf 1_{\{T_{\mathrm{br}}^{(m)}<\infty\}}\right]
  &=\int_0^\infty \Bigl(\mathbb P\!\left(T_{\mathrm{br}}^{(m)}>t\right)-\mathbb P\!\left(T_{\mathrm{br}}^{(m)}=\infty\right)\Bigr)\,dt\\
  &=\int_0^\infty \Bigl(\mathbb P\!\left(\mathrm{Bin}(m,pD(t))\le q-2\right)-\mathbb P\!\left(\mathrm{Bin}(m,p)\le q-2\right)\Bigr)\,dt,
\end{aligned}
\end{equation}
The identity holds with either side possibly infinite. Finiteness requires integrability of the tail difference; convergence of the integrand to zero alone is insufficient.
\end{proposition}

\begin{proof}
Equation \eqref{eq:broadcast-infty} follows by taking \(t\to\infty\) in \eqref{eq:broadcast-cdf}.
For \eqref{eq:broadcast-mean-trunc}, note that for a nonnegative random variable \(X\) that may take the value \(+\infty\) with positive probability, Tonelli's theorem gives
\[
  \mathbb E[X\mathbf 1_{\{X<\infty\}}]=\int_0^\infty \mathbb P(t<X<\infty)\,dt
  =\int_0^\infty\bigl(\mathbb P(X>t)-\mathbb P(X=\infty)\bigr)\,dt,
\]
using \(\{X>t\}=\{t<X<\infty\}\,\dot\cup\,\{X=\infty\}\). (The plain tail integral \(\int_0^\infty\mathbb P(X>t)\,dt\) diverges whenever \(\mathbb P(X=\infty)>0\), since its integrand tends to \(\mathbb P(X=\infty)\).) Substituting \(X=T_{\mathrm{br}}^{(m)}\) together with
\(
\mathbb P(T_{\mathrm{br}}^{(m)}>t)=\mathbb P(\mathrm{Bin}(m,pD(t))\le q-2)
\)
and \eqref{eq:broadcast-infty} yields the claim.
\end{proof}

\begin{proof}[Proof of Corollary~\ref{cor:broadcast-bft}]
By Proposition~\ref{prop:broadcast}, for each \(t\ge 0\),
\[
  \mathbb P(T_f\le t)=\mathbb P\!\left(\mathrm{Bin}(3f,pD(t))\ge 2f\right).
\]
Write \(\pi(t):=pD(t)\). Since \(p>2/3\) and \(D\) is continuous and strictly increasing, there is a unique \(t_\star\) such that \(\pi(t_\star)=2/3\), i.e., \(t_\star=D^{-1}(2/(3p))\).

Fix \(\varepsilon>0\). For \(t<t_\star-\varepsilon\) we have \(\pi(t)\le 2/3-\delta\) for some \(\delta=\delta(\varepsilon)>0\), and for \(t>t_\star+\varepsilon\) we have \(\pi(t)\ge 2/3+\delta\). By Hoeffding's inequality applied to \(\mathrm{Bin}(3f,\pi(t))\),
\[
  \sup_{t\le t_\star-\varepsilon}\mathbb P(T_f\le t)
  \le \mathbb P\!\left(\mathrm{Bin}(3f,2/3-\delta)\ge 2f\right)\xrightarrow[f\to\infty]{}0,
\]
and similarly
\[
  \inf_{t\ge t_\star+\varepsilon}\mathbb P(T_f\le t)
  \ge \mathbb P\!\left(\mathrm{Bin}(3f,2/3+\delta)\ge 2f\right)\xrightarrow[f\to\infty]{}1.
\]
This proves \(T_f\xrightarrow{\mathbb P} t_\star\). Moreover,
\(
\mathbb P(T_f<\infty)=\mathbb P(\mathrm{Bin}(3f,p)\ge 2f)\to 1
\)
since \(p>2/3\).

In case (ii), \(m=q-1\), so \(\mathbb P(T_f\le t)=(pD(t))^m\).
Its limit as \(t\to\infty\) is \(p^m\). Since \(D(t)<1\) at every finite \(t\), the \((1-\eta)\)-quantile is finite exactly when \(p^m>1-\eta\); solving for \(D(t)\) gives the stated formula.
\end{proof}

\subsection{Heterogeneous peer classes and a BFT-limit law}\label{app:broadcast-hetero}
The i.i.d.\ formulation of Proposition~\ref{prop:broadcast} is a convenient baseline but can be overly restrictive: networks are heterogeneous, with clusters of peers having different RTT and drop characteristics.
This appendix section provides an exact finite-\(n\) law for independent but non-identical peers and a sharp BFT scaling limit for a two-class model.

\begin{proposition}[Broadcast quorum time under heterogeneous RTT/drop laws]\label{prop:broadcast-hetero}
Fix an eligibility set \(E\) of size \(m\ge q-1\). For each \(j\in E\), let \(\xi_j\in[0,\infty]\) be an independent defective delay with
\[
  \pi_j(t):=\mathbb P(\xi_j\le t)=p_jD_j(t),\qquad t\ge 0,
\]
for some \(p_j\in[0,1]\) and some CDF \(D_j\) on \(\mathbb R_+\).
Let \(T_{\mathrm{br}}^{(m)}\) be the time to receive replies from \(q-1\) distinct peers in \(E\) (i.e., to reach a quorum of \(q\) distinct validators, counting the focal validator).
Then for every \(t\ge 0\),
\begin{equation}\label{eq:broadcast-hetero-cdf}
  \mathbb P\!\left(T_{\mathrm{br}}^{(m)}\le t\right)
  =\sum_{\substack{S\subseteq E\\ |S|\ge q-1}}
  \prod_{j\in S}\pi_j(t)\prod_{j\in E\setminus S}\bigl(1-\pi_j(t)\bigr)
  =\mathbb P\!\left(\sum_{j\in E}\mathrm{Bernoulli}\bigl(\pi_j(t)\bigr)\ge q-1\right),
\end{equation}
where the Bernoulli variables are independent.
Moreover, if \(E\) is partitioned into \(K\) classes with sizes \(m_k\) and common success-by-time-\(t\) probabilities \(\pi_k(t)\) within each class, then
\begin{equation}\label{eq:broadcast-hetero-classes}
  \mathbb P\!\left(T_{\mathrm{br}}^{(m)}\le t\right)
  =\sum_{\substack{a_1,\dots,a_K\\ a_1+\cdots+a_K\ge q-1}}
  \prod_{k=1}^{K}\binom{m_k}{a_k}\bigl(\pi_k(t)\bigr)^{a_k}\bigl(1-\pi_k(t)\bigr)^{m_k-a_k}.
\end{equation}
\end{proposition}

\begin{proof}
Fix \(t\ge 0\). For each peer \(j\), let \(I_j(t):=\mathbf 1_{\{\xi_j\le t\}}\). Then \(I_j(t)\sim \mathrm{Bernoulli}(\pi_j(t))\), independent across \(j\), and
\[
  \{T_{\mathrm{br}}^{(m)}\le t\}
  =\left\{\sum_{j\in E} I_j(t)\ge q-1\right\}.
\]
This gives \eqref{eq:broadcast-hetero-cdf} (subset expansion of the same event).

If peers are partitioned into \(K\) classes with common within-class probability \(\pi_k(t)\), then the class counts are independent binomials \(A_k(t)\sim\mathrm{Bin}(m_k,\pi_k(t))\), and
\[
  \{T_{\mathrm{br}}^{(m)}\le t\}
  =\left\{\sum_{k=1}^K A_k(t)\ge q-1\right\},
\]
which is exactly \eqref{eq:broadcast-hetero-classes}.
\end{proof}

\begin{corollary}[BFT-limit ``quantile law'' with two peer classes]\label{cor:broadcast-bft-2class}
\leavevmode\par\noindent
Assume the near-synchronous eligibility regime \(m=n-1\). Consider the BFT scaling \(n=3f+1\),\allowbreak\ \(m=3f\),\allowbreak\ \(q=2f+1\).
Partition the peers into a ``fast'' class of size \(m_f=\lfloor 3\rho f\rfloor\) and a ``slow'' class of size \(m_s=3f-m_f\), with some \(\rho\in(0,1)\).
Assume within each class, peers are i.i.d.\ with success-by-time-\(t\) probabilities
\[
  \pi_f(t)=p_fD_f(t),\qquad \pi_s(t)=p_sD_s(t),
\]
where \(p_f,p_s\in(0,1]\) and \(D_f,D_s\) are continuous and strictly increasing.
Let \(T_f^{\mathrm{2cl}}\) be the broadcast quorum time.
Assume \(\rho p_f+(1-\rho)p_s>2/3\) and that there is a unique \(t_\star\) such that
\begin{equation}\label{eq:2class-quantile}
  \rho\,\pi_f(t_\star)+(1-\rho)\,\pi_s(t_\star)=\frac{2}{3}.
\end{equation}
Then \(T_f^{\mathrm{2cl}}\xrightarrow[f\to\infty]{\mathbb P} t_\star\).
If additionally \(\rho p_f<2/3\), then necessarily
\begin{equation}\label{eq:2class-slow-lb}
  D_s(t_\star)\ \ge\ \frac{\frac{2}{3}-\rho p_f}{(1-\rho)p_s},
\end{equation}
so the slow class must contribute a non-vanishing fraction of replies in the BFT limit.
\end{corollary}

\begin{proof}
By Proposition~\ref{prop:broadcast-hetero} specialized to two classes, for each \(t\ge 0\),
\[
  \mathbb P(T_f^{\mathrm{2cl}}\le t)
  =\mathbb P\!\left(\mathrm{Bin}(m_f,\pi_f(t))+\mathrm{Bin}(m_s,\pi_s(t))\ge 2f\right).
\]
Write \(S_f(t)\sim\mathrm{Bin}(m_f,\pi_f(t))\), \(S_s(t)\sim\mathrm{Bin}(m_s,\pi_s(t))\), independent, and \(S(t):=S_f(t)+S_s(t)\). Then
\(
\mathbb P(T_f^{\mathrm{2cl}}\le t)=\mathbb P(S(t)\ge 2f).
\)
Let
\[
  \mu_f(t):=\frac{m_f}{3f}\pi_f(t),\qquad \mu_s(t):=\frac{m_s}{3f}\pi_s(t),\qquad \mu(t):=\mu_f(t)+\mu_s(t).
\]
Then \(\mathbb E[S(t)]=3f\,\mu(t)\), and \(\mu(t)\to \rho \pi_f(t)+(1-\rho)\pi_s(t)\) as \(f\to\infty\).
Fix \(\varepsilon>0\). By continuity and strict monotonicity of \(t\mapsto \rho \pi_f(t)+(1-\rho)\pi_s(t)\), there exists \(\delta=\delta(\varepsilon)>0\) such that
\[
  \rho \pi_f(t)+(1-\rho)\pi_s(t)\le \frac{2}{3}-\delta\quad\text{for all }t\le t_\star-\varepsilon,
  \qquad
  \rho \pi_f(t)+(1-\rho)\pi_s(t)\ge \frac{2}{3}+\delta\quad\text{for all }t\ge t_\star+\varepsilon.
\]
For \(f\) large enough, the same bounds hold with \(\mu(t)\) in place of \(\rho \pi_f(t)+(1-\rho)\pi_s(t)\), up to shrinking \(\delta\) by a factor of \(1/2\).
Since \(S(t)\) is a sum of \(m=3f\) independent \(\{0,1\}\)-valued variables, Hoeffding's inequality gives, for any fixed \(t\),
\[
  \mathbb P\!\left(\frac{S(t)}{3f}-\mu(t)\ge a\right)\le \exp(-2(3f)a^2),
  \qquad
  \mathbb P\!\left(\mu(t)-\frac{S(t)}{3f}\ge a\right)\le \exp(-2(3f)a^2).
\]
Therefore, for \(t\le t_\star-\varepsilon\),
\[
  \mathbb P(T_f^{\mathrm{2cl}}\le t)
  =\mathbb P\!\left(\frac{S(t)}{3f}\ge \frac{2}{3}\right)
  \le \mathbb P\!\left(\frac{S(t)}{3f}-\mu(t)\ge \frac{\delta}{4}\right)
  \xrightarrow[f\to\infty]{}0,
\]
and similarly, for \(t\ge t_\star+\varepsilon\),
\[
  \mathbb P(T_f^{\mathrm{2cl}}\le t)
  \ge 1-\mathbb P\!\left(\mu(t)-\frac{S(t)}{3f}\ge \frac{\delta}{4}\right)
  \xrightarrow[f\to\infty]{}1.
\]
This implies \(T_f^{\mathrm{2cl}}\xrightarrow{\mathbb P} t_\star\).
For the slow-class lower bound, note that \(\pi_f(t)\le p_f\) for all \(t\), so \eqref{eq:2class-quantile} implies \((1-\rho)\pi_s(t_\star)\ge 2/3-\rho p_f\). Since \(\pi_s(t_\star)=p_sD_s(t_\star)\), \eqref{eq:2class-slow-lb} follows.
\end{proof}

\subsection{Adversarial behavior: scheduling, withholding, and slowdown}\label{app:adversary}
This appendix discusses how to incorporate adversarial behavior into the stochastic threshold clock calculus. Classical distributed computing models allow an adversary to schedule message deliveries subject to a synchrony assumption (e.g., partial synchrony), and Byzantine validators may refuse to respond or may behave strategically. At the level of the threshold clock primitive, both effects enter as worst-case perturbations of per-peer completion times and success probabilities.

\subsection*{Monotonicity of threshold clocks}
Fix a focal validator and an eligibility set \(E\) of size \(m\). Let \(\{\xi_j\}_{j\in E}\) be the per-peer completion times (possibly \(+\infty\) for non-replies), and let \(T\) be the tick time in the broadcast model, i.e., the \((q-1)\)-st order statistic of \(\{\xi_j\}\) (Proposition~\ref{prop:broadcast}). The map \((\xi_j)_{j\in E}\mapsto T\) is coordinatewise nondecreasing: delaying any peer cannot make the tick earlier.

\begin{lemma}[Order-statistic perturbation bound]\label{lem:adv-order}
Let \(\{\xi_j\}_{j\in E}\) and \(\{\xi'_j\}_{j\in E}\) be two collections of completion times such that almost surely, for every \(j\in E\),
\[
  \xi_j\ \le\ \xi'_j\ \le\ \xi_j+\Delta
\]
for some \(\Delta\ge 0\). Let \(T\) and \(T'\) be the corresponding \((q-1)\)-st order statistics. Then almost surely,
\[
  T\ \le\ T'\ \le\ T+\Delta.
\]
Consequently, the liveness curves satisfy \(t\mapsto \mathbb P(T'\le t)\le \mathbb P(T\le t)\) and \(\mathbb P(T'\le t)\ge \mathbb P(T\le t-\Delta)\) for all \(t\).
\end{lemma}

\begin{proof}
The lower bound \(T\le T'\) follows from coordinatewise monotonicity of order statistics. For the upper bound, define \(\tilde \xi_j:=\xi_j+\Delta\). Since \(\xi'_j\le \tilde \xi_j\) for all \(j\), the corresponding order statistics satisfy \(T'\le \tilde T\), where \(\tilde T\) is the \((q-1)\)-st order statistic of \(\{\tilde \xi_j\}\). But \(\tilde T=T+\Delta\) because adding a constant shifts every order statistic by that constant.
The liveness-curve inequalities are immediate from the almost-sure bounds.
\end{proof}

\subsection*{Bounded additional delays}
Suppose each honest reply has a baseline delay \(\tau\sim D\), and an adversary can add \(\zeta\in[0,\Delta]\), possibly adaptively. Lemma~\ref{lem:adv-order} gives \(T\le T'\le T+\Delta\), so each finite completion quantile increases by at most \(\Delta\). If \(T\) converges in probability to \(t_\star\), then for each \(\varepsilon>0\), \(T'\) lies in \([t_\star-\varepsilon,t_\star+\Delta+\varepsilon]\) with probability tending to one. This assumption bounds the additional delay. It does not impose the bound on total delay used in partial synchrony~\cite{DLS88}; \(\tau+\zeta\) can remain unbounded.

\subsection*{Byzantine withholding as heterogeneity}
Appendix~\ref{app:broadcast-hetero} already allows per-peer laws \(\pi_j(t)=p_jD_j(t)\). A Byzantine peer that withholds its share can be modeled as \(p_j=0\) (equivalently \(\xi_j=+\infty\) almost surely). More refined behaviors (selective responding, adversarially enlarged delays) correspond to smaller \(p_j\) and stochastically larger reply times (smaller CDF values \(D_j(t)\)), and again slow the clock by monotonicity.
The basic feasibility condition is that the number of peers that can eventually respond must be at least \(q-1\); otherwise \(\mathbb P(T<\infty)=0\).

\subsection*{BFT worst case: quorum inflation and extreme-value slowdown}
Consider a BFT system with \(n=3f+1\) validators and up to \(f\) Byzantine validators. A common progress gate is a certificate of size \(q=2f+1\), so a validator needs replies from \(q-1=2f\) peers.
We model the adversary in two layers:
(i) the \(f\) Byzantine validators do not respond (or respond with unusable errors), and
(ii) each honest response can be delayed by an additional \(\zeta_j\in[0,\Delta]\).
Under (i), there are exactly \(m=n-1-f=2f\) honest peers available, so the threshold clock requires \emph{all} of them.
For the baseline (without additive delays), let \(\xi_j\) be i.i.d.\ honest completion times with \(\mathbb P(\xi_j\le t)=pD(t)\). Then the tick time is the maximum
\[
  T_{\max}:=\max_{1\le j\le m}\xi_j,
\qquad\text{so}\qquad
  \mathbb P(T_{\max}\le t)=\bigl(pD(t)\bigr)^{m}.
\]
Define the upper-tail quantile by
\(
q_{1-\eta}(X):=\inf\{t:\mathbb P(X\le t)\ge 1-\eta\}
\), \(\eta\in(0,1)\).
Then
\begin{equation}\label{eq:byz-max-quantile}
  q_{1-\eta}(T_{\max})
  =D^{-1}\!\left(\frac{(1-\eta)^{1/m}}{p}\right),
\end{equation}
provided the argument \((1-\eta)^{1/m}/p\) lies in \((0,1)\). Under the strictly increasing delay law of Corollary~\ref{cor:broadcast-bft}, the quantile is infinite when this argument is at least \(1\). When \(p<1\) is fixed and \(m\) grows, \(\mathbb P(T_{\max}<\infty)=p^m\to 0\), reflecting that requiring \emph{all} honest peers is incompatible with constant per-peer drop probability unless retries drive the eventual success probability to \(1\).

With additional bounded delays \(\zeta_j\in[0,\Delta]\), we have
\[
  q_{1-\eta}(T_{\max}^{\mathrm{adv}})
  \le q_{1-\eta}(T_{\max})+\Delta
\]
by Lemma~\ref{lem:adv-order}.
Even when \(p=1\), \eqref{eq:byz-max-quantile} lies in the extreme upper tail: \((1-\eta)^{1/m}=1-\Theta(1/m)\). For lognormal RTTs \(\log \tau\sim\mathcal N(\mu_d,\sigma_d^2)\), this yields an extreme-value penalty
\[
  q_{1-\eta}(T_{\max})
  =\exp\!\Bigl(\mu_d+\sigma_d\,\Phi_{\mathrm N}^{-1}\bigl((1-\eta)^{1/m}\bigr)\Bigr)
  \approx \exp\!\Bigl(\mu_d+\sigma_d\sqrt{2\log(m/\eta)}\Bigr),
\]
where the approximation uses the standard Gaussian tail inversion \(\Phi_{\mathrm N}^{-1}(1-\varepsilon)\sim \sqrt{2\log(1/\varepsilon)}\) as \(\varepsilon\downarrow 0\).
Compared to the central-quantile law \(t_\star=D^{-1}(2/(3p))\) from Corollary~\ref{cor:broadcast-bft}, Byzantine withholding pushes the clock from a \emph{quorum quantile} regime into an \emph{extreme-value} regime, which is particularly damaging under heavy tails.

\section{Timeout and Congestion Analysis}\label{app:appendix-timeout}

\subsection{Proofs and illustrations for Section~\ref{sec:timeouts}}\label{app:timeout-proofs}

\paragraph*{Auxiliary survival identity.}
For completeness, we first record the survival form corresponding to~\eqref{eq:timeout-cdf}:
\begin{equation}\label{eq:timeout-survival}
  \mathbb P(S_{\theta,b}>t)=\prod_{k=0}^{N_b(t)-1}\bigl(1-pD(t-s_k(\theta,b))\bigr),\qquad t\ge 0.
\end{equation}

\begin{proof}[Proof of Proposition~\ref{prop:timeout-first-reply}]
Fix \(t\ge 0\) and let \(\tau_k\) be the (defective) RTT of attempt \(k\), i.i.d.\ across \(k\) with \(\mathbb P(\tau_k\le u)=pD(u)\). Associate each scheduled attempt \(k\) with the independent defective RTT \(\tau_k\). Under accept-late-replies semantics, \(S_{\theta,b}=\inf_{k\ge0}\{s_k(\theta,b)+\tau_k\}\). Thus \(S_{\theta,b}\le t\) iff \(s_k(\theta,b)+\tau_k\le t\) for some \(k\). Attempts with \(s_k(\theta,b)>t\) cannot satisfy the inequality (since \(\tau_k\ge 0\)), so the relevant indices are \(k=0,1,\dots,N_b(t)-1\). Hence
\[
  \{S_{\theta,b}>t\}=\bigcap_{k=0}^{N_b(t)-1}\{\tau_k>t-s_k(\theta,b)\},
\]
and by independence of \(\{\tau_k\}\),
\[
  \mathbb P(S_{\theta,b}>t)=\prod_{k=0}^{N_b(t)-1}\bigl(1-pD(t-s_k(\theta,b))\bigr),
\]
which is~\eqref{eq:timeout-survival}. Taking complements gives~\eqref{eq:timeout-cdf}. Moreover, the quorum time \(T_{\mathrm{br},\theta,b}^{(m)}\) is the \((q-1)\)-st order statistic of the i.i.d.\ per-peer first-reply times \(\{S_{\theta,b,j}\}_{j\in E}\). Equivalently, \(T_{\mathrm{br},\theta,b}^{(m)}\le t\) iff at least \(q-1\) peers satisfy \(S_{\theta,b,j}\le t\). Since
\[
  \sum_{j\in E}\mathbf 1_{\{S_{\theta,b,j}\le t\}}\sim \mathrm{Bin}(m,p_{\theta,b}(t)),
\]
\eqref{eq:timeout-quorum-cdf} follows.
\end{proof}

\begin{proof}[Proof of Remark~\ref{cor:timeout-bft}]
For fixed \(t<t_{\star,\theta,b}\), \(p_{\theta,b}(t)<2/3\), so the binomial tail in \eqref{eq:timeout-quorum-cdf} tends to zero. For fixed \(t>t_{\star,\theta,b}\), it tends to one. These two limits give convergence in probability.
\end{proof}

\subsection{Timeout tuning and robustness}\label{app:tuning}
This subsection consolidates practical implications of {Section~\ref{sec:critical-timeout}}: how to tune \(\theta\), how to interpret \(L_{\max}\) and \(C_{\mathrm{cap}}\), and which conclusions are model-dependent versus structural.

\paragraph*{Robustness margin.}
Additional delay or loss increases quorum times under the coupling of
Appendix~\ref{app:adversary}, but can raise or lower the ratio
\(\Phi_{\theta,b}=C/\bar Q\). Its effect on \(\theta_c\) must therefore
be re-evaluated for the changed response law. A margin \(\Delta>0\) imposed through
\(\theta\ge\theta_c+\Delta\) allows uncertainty in the equilibrium
boundary to be considered separately from latency and queueing constraints.

\paragraph*{Estimating \texorpdfstring{\(\theta_c\)}{theta_c}.}
Under the regularity assumptions of Theorem~\ref{thm:congestion-collapse},
the least equilibrium \(\ell^\star(\theta)\) is nonincreasing in \(\theta\),
so \(\theta_c\) can be estimated by bisection. For each candidate
\(\theta\), locate the least fixed point of \(\Gamma_\theta\) and determine
whether it equals \(L_{\max}\). A search on a finite load grid gives a
numerical candidate and may miss a tangential or narrowly separated
earlier root. A measured dynamic rate is a separate comparison with this
equilibrium prediction.

\paragraph*{Quorum before the first retry.}
Assume \(D_\ell\equiv D\) is continuous and strictly increasing and \(p_{\ell}\) is nonincreasing. Define the smallest attempt-success probability over the load range by
\begin{equation}\label{eq:p-min}
  p_{\min}:=p_{L_{\max}}.
\end{equation}
For \(p_{\min}>2/3\), set
\begin{equation}\label{eq:theta-safe}
  \theta_{\mathrm{safe}}:=D^{-1}\!\left(\frac{2}{3p_{\min}}\right).
\end{equation}
If \(\theta>\theta_{\mathrm{safe}}\), then \(p_{\ell}D(\theta)>2/3\) uniformly in \(\ell\in[0,L_{\max}]\). In the crash-free BFT scaling, Hoeffding's inequality therefore gives a probability tending to one of collecting quorum before the first retry, uniformly over those loads. When \(p_{\min}\le2/3\), set \(\theta_{\mathrm{safe}}=\infty\): this argument supplies no finite timeout with that uniform guarantee. The condition concerns first-attempt completion in a large system; it does not prove that an equilibrium is below the cap or that queue lengths are stable.

\begin{corollary}[Lognormal quorum-by-timeout bound]\label{cor:theta-safe-lognormal}
If \(\log\tau\sim\mathcal N(\mu_d,\sigma_d^2)\) and \(p_{\min}>2/3\), then
\[
  \theta_{\mathrm{safe}}
  =\exp\!\Bigl(\mu_d+\sigma_d\,\Phi_{\mathrm N}^{-1}\!\Bigl(\frac{2}{3p_{\min}}\Bigr)\Bigr).
\]
At fixed \(\mu_d\) and \(p_{\min}\), this bound grows exponentially in \(\sigma_d\).
\end{corollary}

\paragraph*{Optimal timeout under feedback.}
For concreteness we work in the periodic case \(b=1\); the same construction extends to any \(b\ge 1\) by replacing \(p_{\theta,1}\) with \(p_{\theta,b}\) below.
The parameter \(\theta\) plays two roles: it determines how often a validator re-issues peer requests, and (through the load fixed point) it changes the operating network law.
For a fixed \(\theta>\theta_c\), let \(\ell^\star(\theta)\) be the least equilibrium load.
At this operating point, a single request attempt succeeds with probability \(p_{\ell^\star(\theta)}\) and (conditional on success) has RTT CDF \(D_{\ell^\star(\theta)}\).
With periodic retries, the probability that a fixed peer has replied by time \(t\) is therefore
\[
  p_{\theta,\ell^\star(\theta)}(t)
  :=1-\prod_{r=0}^{\lfloor t/\theta\rfloor}\Bigl(1-p_{\ell^\star(\theta)}\,D_{\ell^\star(\theta)}(t-r\theta)\Bigr),
\]
which is \eqref{eq:timeout-cdf} (at \(b=1\)) with \((p,D)\) replaced by \((p_{\ell^\star(\theta)},D_{\ell^\star(\theta)})\).
We use the \(2/3\) quantile of this curve as a timing proxy at the least equilibrium,
\[
  u_\star^{\mathrm{eq}}(\theta)
  :=\inf\Bigl\{t\ge 0:\ p_{\theta,\ell^\star(\theta)}(t)\ge \frac{2}{3}\Bigr\}.
\]
For a fixed reply law with a strict crossing at \(2/3\), the argument of Remark~\ref{cor:timeout-bft} gives concentration at this quantile.
A natural control objective is then \(\inf_{\theta>\theta_c} u_\star^{\mathrm{eq}}(\theta)\).
Decreasing \(\theta\) creates more retry opportunities in a fixed environment, but under feedback it also tends to increase \(\ell^\star(\theta)\), which degrades timely success through \((p_{\ell},D_\ell)\).
The objective must therefore be evaluated using the response law at each equilibrium, rather than only the timing law at a fixed load.

\begin{remark}[The two load parameters]\label{rem:saturation-quantiles}
In the exponential response law, \(C_{\mathrm{cap}}\) controls how quickly attempt success falls with load, while \(L_{\max}\) caps the load supplied to that law. Both have units of requests/s/validator. The generated request rate can exceed \(L_{\max}\). For a specified success probability \(p_{\min}=p_{L_{\max}}\), the parameters satisfy \(L_{\max}=C_{\mathrm{cap}}\log(p_{\max}/p_{\min})\). This assumed response law is not derived from a queueing model.
\end{remark}

\begin{remark}[Other response curves]\label{rem:collapse-universal}
The collapse mechanism is not tied to the specific exponential form.
For periodic retries, the counting argument uses (i) no progress before \(d_0\), and (ii) a lower bound \(\Phi_\theta(\ell)\ge c_{n,m,q}/\theta\) for small \(\theta\).
Together with continuity of the load map and its ordering in the timeout, these properties give a positive boundary below which the least fixed point equals \(L_{\max}\). The finite-mean and response assumptions in Theorem~\ref{thm:congestion-collapse} supply the needed regularity.
\end{remark}

\subsubsection{Hypothetical capacity inputs and delay sensitivity}\label{app:recipe-sensitivity}

To illustrate the capacity term in~\eqref{eq:recipe-timeout}, assume \(d_0=2\)ms throughout the modeled load range and \(L_{\max}=100{,}000\) requests/s/validator, with \(n=61\), \(m=60\), and \(q=h=41\). These are hypothetical inputs, not production capacity measurements. The fitted lognormal approximates delay quantiles; the positive RTT floor is an additional assumption for the equilibrium bound. Under the remaining assumptions of Theorem~\ref{thm:congestion-collapse}, these inputs give
\[
  \hat\theta_{\mathrm{stab}}(1)\approx0.86\,\mathrm{ms},\qquad
  \hat\theta_{\mathrm{stab}}(2)\approx0.50\,\mathrm{ms}.
\]
Both bounds are below the fitted quorum waiting scale of \(32.4\)ms, so the combined rule with \(\delta=0.2\) gives approximately \(39\)ms for both schedules. With the same delay inputs but a hypothetical budget of \(31{,}000\) requests/s/validator, the periodic-retry bound becomes \(60\)ms and the combined rule gives \(72\)ms.

Table~\ref{tab:recipe-applied} varies the log-standard deviation of the illustrative RTT approximation in Section~\ref{sec:recipe-applied}, keeping its log-mean fixed at \(-4.187+\ln2\) (median approximately \(30.4\)ms). The first row uses the fitted spread; the other rows are synthetic cases.

\begin{table}[htbp]
\centering
\caption[Delay sensitivity under a hypothetical capacity budget]{Delay sensitivity with median RTT approximately \(30.4\)ms, assumed \(\hat p=1\), \(m=60\), hypothetical \(d_0=2\)ms and \(L_{\max}=100{,}000\) requests/s/validator, and allowance \(1+\delta=1.2\). For \(b=1\) and \(b=2\), the quorum quantile exceeds the sufficient capacity bound in all three cases.}
\label{tab:recipe-applied}
\small
\begin{tabular}{lccc}
\toprule
Delay inputs & \(\hat\sigma_d\) & \(\hat t_\star\) (ms) & \(\hat\theta_{\mathrm{rec}}\) (ms) \\
\midrule
Median-peer approximation & 0.147 & 32.4 & 38.8 \\
Synthetic moderate jitter & 0.50 & 37.7 & 45.2 \\
Synthetic high jitter & 1.00 & 46.7 & 56.1 \\
\bottomrule
\end{tabular}
\end{table}

For periodic retries, the capacity bound is at least the quorum waiting scale precisely when
\[
  \frac{m}{d_0}<L_{\max}\le
  \frac{m}{d_0}+\frac{m}{\hat t_\star}
  \approx31{,}900\ \text{requests/s/validator}.
\]
The lower inequality is needed for~\eqref{eq:theta-c-bounds} to apply. Thus, for these hypothetical inputs, the capacity bound determines the recommendation for budgets between \(30{,}000\) and approximately \(31{,}900\) requests/s/validator. At or below \(30{,}000\), this sufficient bound is unavailable; assessing equilibrium saturation then requires the load-dependent reply law.

\paragraph*{Critical-timeout bounds.}\label{sec:critical-timeout-calibrated}
For the hypothetical \(d_0=2\)ms and \(L_{\max}=100{,}000\) inputs, equations~\eqref{eq:theta-c-lower} and~\eqref{eq:theta-c-bounds} give approximately \(0.072\le\theta_c(1)\le0.86\)ms under the theorem's assumptions. Both bounds are below the assumed RTT floor and the delay-based reference timeout. These are model bounds, not measurements of production equilibrium load.

\subsection{Message complexity and system-level throughput}\label{app:messages}
We write \(C_{\theta,b}(\ell):=C(\theta,b,\ell)\) and \(\bar Q_{\theta,b}(\ell):=\bar Q(\theta,b,\ell)\).
This appendix records the exact message-volume formulas used by the congestion-coupling model. For notational brevity we treat the periodic case \(b=1\) throughout, writing \(p_\theta:=p_{\theta,1}\), \(t_{\star,\theta}:=t_{\star,\theta,1}\), \(T^{(m)}_{\mathrm{br},\theta}:=T^{(m)}_{\mathrm{br},\theta,1}\), and \(S_\theta:=S_{\theta,1}\); the extension to general \(b\ge 1\) follows the same arguments with the schedule \(s_k(\theta,b)\) of Section~\ref{sec:timeouts} replacing the periodic \(k\theta\).

\subsubsection{Message complexity}\label{subsec:timeouts-messages}
Throughout this subsection, assume \(q\ge2\) and a continuous RTT law with \(D(0)=0\). Thus the initial requests precede all replies, and replies coincide with scheduled send times with probability zero.

\begin{proposition}[Per-peer request count up to a fixed time]\label{prop:timeout-messages}
Fix \(\theta>0\) and consider a single peer with first-reply time \(S_\theta\) from Proposition~\ref{prop:timeout-first-reply}.
Let \(N_\theta(t)\) be the number of requests sent to this peer up to time \(t\ge 0\) under the periodic-timeout policy. Then
\[
  \mathbb E[N_\theta(t)]
  =\sum_{k=0}^{\lfloor t/\theta\rfloor}\mathbb P(S_\theta>k\theta)
  =\sum_{k=0}^{\lfloor t/\theta\rfloor}\prod_{r=0}^{k}\bigl(1-pD(r\theta)\bigr).
\]
In particular, if \(\mathbb P(S_\theta<\infty)=1\), then the expected number of requests until the first reply is
\[
  \mathbb E[N_\theta(\infty)]
  =\sum_{k=0}^{\infty}\prod_{r=0}^{k}\bigl(1-pD(r\theta)\bigr).
\]
\end{proposition}

\begin{proof}
Under the timeout policy, a request is sent at time \(k\theta\) if and only if \(S_\theta>k\theta\). Therefore
\(
N_\theta(t)=\sum_{k=0}^{\lfloor t/\theta\rfloor}\mathbf 1_{\{S_\theta>k\theta\}}.
\)
Taking expectations yields \(\mathbb E[N_\theta(t)]=\sum_{k=0}^{\lfloor t/\theta\rfloor}\mathbb P(S_\theta>k\theta)\). The closed form follows from \eqref{eq:timeout-survival} at times \(t=k\theta\), since then
\(
\mathbb P(S_\theta>k\theta)=\prod_{r=0}^{k}(1-pD(r\theta)).
\)
\end{proof}

\begin{proposition}[Expected requests until quorum]\label{prop:timeout-messages-until-quorum}
In the periodic timeout model with eligibility size \(m\) and quorum threshold \(q\), let \(T_{\mathrm{br},\theta}^{(m)}\) be the quorum time defined in Proposition~\ref{prop:timeout-first-reply} with \(b=1\), and let \(N_{\theta,j}(t)\) be the number of requests sent to peer \(j\) up to time \(t\) under the timeout policy (as in Proposition~\ref{prop:timeout-messages}).
Define the total number of requests sent up to the moment quorum is reached by
\[
  M_{\theta}:=\sum_{j\in E} N_{\theta,j}\!\left(T_{\mathrm{br},\theta}^{(m)}\right).
\]
Let \(p_\theta(\cdot)\) be the per-peer first-reply CDF from \eqref{eq:timeout-cdf}, and for \(k=0,1,\ldots\) write \(p_k:=p_\theta(k\theta)\).
Then the expected number of requests \emph{per peer} until quorum is
\begin{equation}\label{eq:msg-until-quorum}
  \frac{1}{m}\,\mathbb E[M_{\theta}]
  =\sum_{k=0}^{\infty} (1-p_k)\,\mathbb P\!\left(\mathrm{Bin}(m-1,p_k)\le q-2\right),
\end{equation}
and hence
\[
  \mathbb E[M_{\theta}]
  =m\sum_{k=0}^{\infty} (1-p_k)\,\mathbb P\!\left(\mathrm{Bin}(m-1,p_k)\le q-2\right).
\]
\end{proposition}

\begin{proof}
Fix a peer \(j\in E\). Under the periodic-timeout policy, a request is sent to \(j\) at time \(k\theta\) if and only if (i) quorum has not yet been reached strictly before \(k\theta\), and (ii) no reply from \(j\) has arrived strictly before \(k\theta\), i.e., \(S_{\theta,j}>k\theta\). Thus
\[
  N_{\theta,j}\!\left(T_{\mathrm{br},\theta}^{(m)}\right)
  =\sum_{k=0}^{\infty}\mathbf 1_{\{k\theta<T_{\mathrm{br},\theta}^{(m)}\}}\,\mathbf 1_{\{S_{\theta,j}>k\theta\}}.
\]
Summing over peers and taking expectations, Fubini's theorem and symmetry yield
\[
  \mathbb E[M_{\theta}]
  =m\sum_{k=0}^{\infty}\mathbb P\!\left(k\theta<T_{\mathrm{br},\theta}^{(m)},\,S_{\theta,1}>k\theta\right).
\]
Fix \(k\). Conditional on the event \(\{S_{\theta,1}>k\theta\}\), quorum has not yet been reached by time \(k\theta\) if and only if among the remaining \(m-1\) peers, at most \(q-2\) have replied by time \(k\theta\). Since the \(\{S_{\theta,j}\}\) are i.i.d.\ with \(\mathbb P(S_{\theta,j}\le k\theta)=p_k\), the number of replies among peers \(2,\dots,m\) by time \(k\theta\) is \(\mathrm{Bin}(m-1,p_k)\), independent of \(S_{\theta,1}\). Therefore
\[
\begin{aligned}
  \mathbb P\!\left(k\theta<T_{\mathrm{br},\theta}^{(m)},\,S_{\theta,1}>k\theta\right)
  &=\mathbb P(S_{\theta,1}>k\theta)\,\mathbb P\!\left(\mathrm{Bin}(m-1,p_k)\le q-2\right)\\
  &=(1-p_k)\,\mathbb P\!\left(\mathrm{Bin}(m-1,p_k)\le q-2\right),
\end{aligned}
\]
which gives \eqref{eq:msg-until-quorum}.
\end{proof}

\subsubsection{From one validator to a quorum of validators}\label{subsec:timeouts-global}
So far we have analyzed a single validator's advancement time and its message cost. We now lift the model to \(n\) validators starting a round simultaneously and ask: how long until a \emph{quorum of validators} has advanced, and how many messages were sent up to that time?

Recall the system-level quorum time \(Q_{\theta,b,\ell}^{(h)}\) and message count \(M_{\theta,b,\ell}^{(h)}\) from Definition~\ref{def:system-quorum-time}: \(n\) validators start the same round at time \(0\), each advancing once it has collected \(q-1\) distinct peer replies, with i.i.d.\ advancement times \(T_1,\dots,T_n\) having the timeout-quorum CDF \(G_{\theta,b}\) from~\eqref{eq:timeout-quorum-cdf}, and \(Q_{\theta,b,\ell}^{(h)}=\inf\{t\ge 0:|\{i:T_i\le t\}|\ge h\}\). In BFT systems with \(n=3f+1\) the natural threshold is \(h=q=2f+1\) \cite{LamportBGP,CastroLiskov99}, which we use throughout. For brevity we suppress the \((b,\ell)\) subscripts and write \(Q_\theta^{(h)}\), \(G_\theta\), \(p_\theta\) in the periodic case \(b=1\) (see the note at the start of Appendix~\ref{app:messages}).

\begin{theorem}[Time until \(h\) validators advance]\label{thm:system-quorum-time}
Under the assumptions of Definition~\ref{def:system-quorum-time}, for every \(t\ge 0\),
\begin{equation}\label{eq:system-quorum-cdf}
  \mathbb P\!\left(Q_{\theta}^{(h)}\le t\right)
  =\sum_{a=h}^{n}\binom{n}{a}\bigl(G_\theta(t)\bigr)^{a}\bigl(1-G_\theta(t)\bigr)^{n-a},
\end{equation}
where \(G_\theta(t)=\mathbb P(T_1\le t)\) is given explicitly by \eqref{eq:timeout-quorum-cdf}.
\end{theorem}

\begin{proof}
Fix \(t\ge 0\). The number of validators that have advanced by time \(t\) is
\(
  Z(t):=\sum_{i=1}^{n}\mathbf 1_{\{T_i\le t\}}.
\)
Since the \(T_i\) are i.i.d.\ with \(\mathbb P(T_i\le t)=G_\theta(t)\), we have \(Z(t)\sim\mathrm{Bin}(n,G_\theta(t))\).
By Definition~\ref{def:system-quorum-time}, \(Q_{\theta}^{(h)}\le t\) if and only if \(Z(t)\ge h\), yielding \eqref{eq:system-quorum-cdf}.
\end{proof}

\begin{corollary}[BFT concentration of the system quorum time]\label{cor:system-quorum-bft}
Consider the BFT scaling \(n=3f+1\), \(m=n-1=3f\), and \(q=h=2f+1\). Let \(Q_{\theta,f}:=Q_\theta^{(h)}\) denote the time until \(2f+1\) validators have advanced.
Assume \(p_\theta\) is continuous and strictly increasing and let \(t_{\star,\theta}\) be the unique solution of \(p_\theta(t_{\star,\theta})=2/3\) (equivalently the limit point from Remark~\ref{cor:timeout-bft}). Then
\[
  Q_{\theta,f}\xrightarrow[f\to\infty]{\mathbb P} t_{\star,\theta}.
\]
\end{corollary}

\begin{proof}
Let \(T_{i,f}\) be a single validator's timeout quorum time in the BFT scaling \(m=3f\), \(q=2f+1\). By Remark~\ref{cor:timeout-bft}, \(T_{i,f}\xrightarrow{\mathbb P} t_{\star,\theta}\).
Fix \(\varepsilon>0\), and define \(t^-:=t_{\star,\theta}-\varepsilon\), \(t^+:=t_{\star,\theta}+\varepsilon\).
Write
\[
  n_f:=3f+1,\qquad h_f:=2f+1,\qquad
  p_f^-:=\mathbb P(T_{1,f}\le t^-),\qquad
  p_f^+:=\mathbb P(T_{1,f}\le t^+).
\]
From \(T_{1,f}\xrightarrow{\mathbb P} t_{\star,\theta}\), we have \(p_f^-\to 0\) and \(p_f^+\to 1\).

Let \(Z_f(t):=\sum_{i=1}^{n_f}\mathbf 1_{\{T_{i,f}\le t\}}\sim \mathrm{Bin}(n_f,\mathbb P(T_{1,f}\le t))\).
By definition, \(Q_{\theta,f}\le t\) iff \(Z_f(t)\ge h_f\).

For \(t^-\): since \(p_f^-\to0\), for all large \(f\), \(p_f^-\le 1/3\). Then
\[
  \mathbb P(Q_{\theta,f}\le t^-)
  =\mathbb P\!\left(Z_f(t^-)\ge h_f\right)
  \le \mathbb P\!\left(\mathrm{Bin}(n_f,p_f^-)\ge \frac{2}{3}n_f\right)
  \le \exp\!\left(-\frac{2}{9}n_f\right)\to 0,
\]
where the last step is Hoeffding's inequality.

For \(t^+\): since \(p_f^+\to1\), for all large \(f\), \(p_f^+\ge 5/6\). Also \(h_f=2f+1\), so
\[
  \mathbb P(Q_{\theta,f}\le t^+)
  =1-\mathbb P\!\left(Z_f(t^+)\le 2f\right)
  \ge 1-\mathbb P\!\left(\mathrm{Bin}(n_f,p_f^+)\le \frac{2}{3}n_f\right)
  \ge 1-\exp\!\left(-\frac{1}{18}n_f\right)\to 1,
\]
again by Hoeffding.

Hence, for every \(\varepsilon>0\),
\[
  \mathbb P(Q_{\theta,f}\le t_{\star,\theta}-\varepsilon)\to 0,
  \qquad
  \mathbb P(Q_{\theta,f}\le t_{\star,\theta}+\varepsilon)\to 1,
\]
which is equivalent to \(Q_{\theta,f}\xrightarrow{\mathbb P} t_{\star,\theta}\).
\end{proof}

\begin{proposition}[Expected requests until \(h\) validators advance]\label{prop:system-messages-until-quorum}
In the setting of Definition~\ref{def:system-quorum-time}, let \(M_{\theta}^{(h)}\) be the total number of requests sent system-wide up to time \(Q_\theta^{(h)}\), counting all validator-to-peer requests (directed).
Let \(p_k:=p_\theta(k\theta)\) and let \(G_k:=G_\theta(k\theta)\).
Then the expected requests \emph{per validator} satisfy
\begin{equation}\label{eq:system-messages}
  \frac{1}{n}\,\mathbb E\!\left[M_{\theta}^{(h)}\right]
  = m\sum_{k=0}^{\infty} (1-p_k)\,
  \mathbb P\!\left(\mathrm{Bin}(m-1,p_k)\le q-2\right)\,
  \mathbb P\!\left(\mathrm{Bin}(n-1,G_k)\le h-1\right).
\end{equation}
\end{proposition}

\begin{proof}
Fix a validator \(i\) and one of its eligible peers \(j\). Under the periodic timeout policy, validator \(i\) sends a request to peer \(j\) at time \(k\theta\) if and only if:
(i) the system-level quorum has not yet been reached strictly before \(k\theta\) (i.e., \(Q_\theta^{(h)}>k\theta\));
(ii) validator \(i\) has not yet advanced strictly before \(k\theta\) (i.e., \(T_i>k\theta\)); and
(iii) \(i\) has not yet received any reply from \(j\) strictly before \(k\theta\) (i.e., the per-peer first-reply time \(S_{i,j}>k\theta\)).
Therefore the total number of directed requests up to time \(Q_\theta^{(h)}\) can be written as
\[
  M_\theta^{(h)}
  =\sum_{i=1}^{n}\sum_{j=1}^{m}\sum_{k=0}^{\infty}
  \mathbf 1_{\{Q_\theta^{(h)}>k\theta\}}\mathbf 1_{\{T_i>k\theta\}}\mathbf 1_{\{S_{i,j}>k\theta\}},
\]
where for each \(i\) we index its \(m\) eligible peers by \(j=1,\dots,m\).
Taking expectations and using symmetry gives
\[
  \frac{1}{n}\mathbb E[M_\theta^{(h)}]
  = m\sum_{k=0}^{\infty}\mathbb P\!\left(Q_\theta^{(h)}>k\theta,\ T_1>k\theta,\ S_{1,1}>k\theta\right).
\]
Fix \(k\). First, within validator \(1\), conditional on \(\{S_{1,1}>k\theta\}\), the event \(\{T_1>k\theta\}\) is equivalent to: among the remaining \(m-1\) peers, at most \(q-2\) have replied by time \(k\theta\). Since \(\mathbb P(S_{1,1}\le k\theta)=p_k\), this yields
\[
  \mathbb P(T_1>k\theta,\ S_{1,1}>k\theta)
  =(1-p_k)\,\mathbb P\!\left(\mathrm{Bin}(m-1,p_k)\le q-2\right).
\]
Next, define the event \(A_k:=\{T_1>k\theta,\ S_{1,1}>k\theta\}\), which depends only on validator \(1\)'s local reply times.
On \(A_k\), validator \(1\) has not advanced by time \(k\theta\), so \(Q_\theta^{(h)}>k\theta\) is equivalent to having at most \(h-1\) advanced validators among the remaining \(n-1\) validators.
By independence across directed validator--peer pairs in Assumption~\ref{ass:frozen-load}, the other validators' advancement indicators are independent of \(A_k\) and satisfy
\(
\sum_{i=2}^{n}\mathbf 1_{\{T_i\le k\theta\}}\sim \mathrm{Bin}(n-1,G_k).
\)
Therefore
\[
  \mathbb P\!\left(Q_\theta^{(h)}>k\theta,\ A_k\right)
  =\mathbb P(A_k)\,\mathbb P\!\left(\mathrm{Bin}(n-1,G_k)\le h-1\right),
\]
and substituting the expression for \(\mathbb P(A_k)\) gives \eqref{eq:system-messages}.
\end{proof}

\paragraph*{General retry-and-backoff message complexity.}
The formula above extends verbatim to the schedule \(s_k(\theta,b)\) of Section~\ref{sec:timeouts}. The three conditions for a directed request identified in the proof of Proposition~\ref{prop:system-messages-until-quorum} --- the system quorum is not yet reached, the local validator has not advanced, and the peer has not yet replied --- do not depend on the retry schedule; only the attempt epochs change from \(k\theta\) to \(s_k(\theta,b)\).

\begin{proposition}[Expected requests until \(h\) validators advance, general backoff]\label{prop:system-messages-general}
Fix \(b\ge 1\) and write \(s_k:=s_k(\theta,b)\), \(p_k:=p_{\theta,b,\ell}(s_k)\), and \(G_k:=G_{\theta,b,\ell}(s_k)\), where \(p_{\theta,b,\ell}\) is the per-peer first-reply CDF \eqref{eq:timeout-cdf} and \(G_{\theta,b,\ell}\) is the single-validator quorum-time CDF induced by \(p_{\theta,b,\ell}\) (cf.\ \eqref{eq:timeout-quorum-cdf}), both at load \(\ell\). Under Definition~\ref{def:system-quorum-time}, the expected number of directed requests per validator sent before \(h\) validators have advanced is
\begin{equation}\label{eq:system-messages-general}
  \frac1n\,\mathbb E\!\left[M_{\theta,b,\ell}^{(h)}\right]
  = m\sum_{k\ge 0}(1-p_k)\,
  \mathbb P\!\left(\mathrm{Bin}(m-1,p_k)\le q-2\right)\,
  \mathbb P\!\left(\mathrm{Bin}(n-1,G_k)\le h-1\right).
\end{equation}
For \(b=1\) (so \(s_k=k\theta\)) this reduces to Proposition~\ref{prop:system-messages-until-quorum}.
\end{proposition}

\begin{proof}
A request from validator \(i\) to peer \(j\) is sent at schedule time \(s_k\) if and only if \(Q_{\theta,b,\ell}^{(h)}>s_k\) (system quorum not reached), \(T_i>s_k\) (validator \(i\) not advanced), and \(S_{i,j}>s_k\) (\(i\) has not yet received a reply from \(j\)). Hence
\[
  M_{\theta,b,\ell}^{(h)}
  =\sum_{i=1}^{n}\sum_{j=1}^{m}\sum_{k\ge 0}
  \mathbf 1_{\{Q_{\theta,b,\ell}^{(h)}>s_k\}}\,
  \mathbf 1_{\{T_i>s_k\}}\,
  \mathbf 1_{\{S_{i,j}>s_k\}}.
\]
Taking expectations, using symmetry, and factoring the joint probability exactly as in the proof of Proposition~\ref{prop:system-messages-until-quorum} --- with \(k\theta\) replaced by \(s_k\) throughout --- yields \eqref{eq:system-messages-general}.
\end{proof}

\begin{corollary}[Universal upper bound on message volume]\label{cor:universal-upper-bound}
For every \(b\ge 1\), almost surely
\[
  M_{\theta,b,\ell}^{(h)}\ \le\ n\,m\,N_b\!\left(Q_{\theta,b,\ell}^{(h)}\right),
\]
where \(N_b(t)=\lfloor K_b(t)\rfloor+1\) counts scheduled attempt times as in Section~\ref{sec:timeouts}. Consequently, for \(h=q\),
\[
  C_{\theta,b}(\ell)=\frac1n\,\mathbb E\!\left[M_{\theta,b,\ell}^{(q)}\right]
  \ \le\ m\,\mathbb E\!\left[N_b\!\left(Q_{\theta,b,\ell}^{(q)}\right)\right].
\]
\end{corollary}

\begin{proof}
Every directed request counted in \(M_{\theta,b,\ell}^{(h)}\) is sent at some epoch \(s_k<Q_{\theta,b,\ell}^{(h)}\), so for each of the \(n\) validators and each of its \(m\) peers the number of requests is at most the number of schedule epochs below the system quorum time, namely \(N_b(Q_{\theta,b,\ell}^{(h)})\). Summing over the \(nm\) directed pairs gives the pathwise bound; dividing by \(n\) and taking expectations gives the bound on \(C_{\theta,b}(\ell)\).
\end{proof}

\subsection{Proofs for Section~\ref{sec:critical-timeout}}\label{app:congestion-proofs}

\begin{proof}[Proof of Lemma~\ref{lem:load-continuity}]
Put \(u=m-q+2\), \(v=n-q+1\), and \(a=uv\). At load \(L_{\max}\),
choose \(\Delta<\infty\) such that
\(\rho:=1-p_\star D_{L_{\max}}(\Delta)\) satisfies \(b\rho^a<1\).
Such a choice exists by propriety of \(D_{L_{\max}}\) and
\eqref{eq:finite-mean-condition}. By time \(s_k+\Delta\), each peer
has had \(k+1\) potential attempts that could succeed with RTT at most
\(\Delta\). Its probability of remaining unresolved is at most
\(\rho^{k+1}\). An unfinished validator requires at least \(u\)
unresolved peers, and an unfinished system requires at least \(v\)
unfinished validators. Independence and two union bounds give
\[
  \mathbb P(Q_{\theta,b,L_{\max}}>s_k+\Delta)
  \le \binom{n}{v}\binom{m}{u}^{v}\rho^{a(k+1)}.
\]
Integrating this bound over successive intervals
\([s_k+\Delta,s_{k+1}+\Delta)\), whose lengths are \(\theta b^k\),
gives a convergent geometric series. Hence
\(\bar Q(\theta,b,L_{\max})<\infty\). A common-quantile coupling
orders the defective reply laws in load, so the same maximum-load clock
dominates all lower-load quorum times. Also, retry gaps are at least
\(\theta\), and therefore
\[
  M_{\theta,b,\ell}^{(q)}/n
  \le m\bigl(1+Q_{\theta,b,\ell}/\theta\bigr).
\]
This proves finiteness of the request count. The common delay floor
gives \(\bar Q\ge d_0\), and the initial request wave gives \(C\ge m\).

For each fixed \(t\), only finitely many attempts can have completed by
\(t\). Their first-reply probabilities in~\eqref{eq:timeout-cdf} are
continuous in \(\ell\), as are the resulting binomial quorum
probabilities. The survival integrand defining \(\bar Q\) is dominated
by the integrable maximum-load survival function. Similarly, every
request indicator in~\eqref{eq:system-messages-general} is nondecreasing
under the common-quantile load coupling; its expectation is bounded by
the corresponding term at \(L_{\max}\), and these terms have a finite
sum. Dominated convergence proves continuity of both means. Their ratio
is continuous because \(\bar Q\ge d_0>0\).
\end{proof}

\begin{proof}[Proof of Lemma~\ref{lem:timeout-monotone}]
Couple the policies \(\theta_1\le\theta_2\) on a common probability space, using the same defective per-attempt delays \(\xi_{ij,k}\in[0,\infty]\) for every directed pair \((i,j)\) and retry index \(k\); at the frozen load \(\ell\) these are i.i.d.\ with the law determined by \((p_{\ell},D_\ell)\), independent of \(\theta\). Under accept-late-replies, the first reply on pair \((i,j)\) is \(S_{ij}^{\theta}=\inf_{k\ge0}\{\theta a_k+\xi_{ij,k}\}\); the local advancement time \(T_i^\theta\) is the \((q-1)\)-st order statistic of \(\{S_{ij}^\theta\}_j\), and the system quorum time \(Q^\theta\) is the \(h\)-th order statistic of \(\{T_i^\theta\}_i\). Since \(a_k\ge0\), each \(\theta a_k+\xi_{ij,k}\) is nondecreasing in \(\theta\), so \(S_{ij}^\theta\), \(T_i^\theta\), and \(Q^\theta\) are pathwise nondecreasing in \(\theta\); in particular \(\bar Q(\theta,b,\ell)=\mathbb E[Q^\theta]\) is nondecreasing in \(\theta\).
Normalizing by \(\theta\), \(S_{ij}^\theta/\theta=\inf_{k\ge0}\{a_k+\xi_{ij,k}/\theta\}\), and each term \(a_k+\xi_{ij,k}/\theta\) is nonincreasing in \(\theta\); the infimum, and likewise the order statistics \(T_i^\theta/\theta\) and \(Q^\theta/\theta\), are therefore nonincreasing in \(\theta\). A request on \((i,j)\) at index \(k\) is counted in \(M^{(h)}\) exactly when \(s_k<\min\{Q^\theta,T_i^\theta,S_{ij}^\theta\}\), i.e.\ (dividing by \(\theta\)) when \(a_k<\min\{Q^\theta/\theta,T_i^\theta/\theta,S_{ij}^\theta/\theta\}\). As the right-hand side is nonincreasing in \(\theta\) and \(a_k\) increasing in \(k\), the number of counted indices is pathwise nonincreasing in \(\theta\); summing over the \(nm\) pairs and taking expectations, \(C(\theta,b,\ell)\) is nonincreasing in \(\theta\). Hence \(\Phi_{\theta,b}(\ell)=C(\theta,b,\ell)/\bar Q(\theta,b,\ell)\), a nonincreasing numerator over a nondecreasing positive denominator, is nonincreasing in \(\theta\).
\end{proof}

\begin{proof}[Proof of Lemma~\ref{lem:scalar-fixed-point}]
Let \(P:=\{\ell\in[0,L_{\max}]:F(\ell)\le\ell\}\). It is nonempty
because \(L_{\max}\in P\), and it is compact by continuity. Its minimum
\(\ell^-\) therefore exists and satisfies \(F(\ell^-)\le\ell^-\).
If the inequality were strict and \(\ell^->0\), continuity would give a
smaller point in \(P\), contradicting minimality. At \(\ell^-=0\),
strict inequality is impossible because \(F\ge0\). Hence
\(F(\ell^-)=\ell^-\), and every other fixed point lies in \(P\) and
is at least \(\ell^-\). Finally, \(F_2\le F_1\) implies
\[
  \{\ell:F_1(\ell)\le\ell\}\subseteq
  \{\ell:F_2(\ell)\le\ell\},
\]
so the minimum for \(F_2\) is no larger than the minimum for \(F_1\).
\end{proof}

\begin{proof}[Proof of Theorem~\ref{thm:congestion-collapse}]
By Lemmas~\ref{lem:load-continuity} and~\ref{lem:timeout-monotone},
\(\Gamma_{\theta,b}\) is continuous in load and pointwise nonincreasing
in \(\theta\). Lemma~\ref{lem:scalar-fixed-point} gives its least fixed
point and the ordering in \(\theta\). Consequently the set of timeouts
with \(\ell^\star(\theta,b)<L_{\max}\) is upward closed. Its infimum
\(\theta_c(b)\), with \(\inf\varnothing=\infty\), gives the split in
part~(A); positivity is proved below. The upper bound in part~(B) and the
periodic lower bound in part~(C) follow from request counts.

\paragraph*{Upper bound: \(\theta_c(b)\le\theta_{\mathrm{stab}}(b)\) (assuming \(L_{\max}>m/d_0\)).}
Write \(Q_{\theta,b}(\ell):=Q_{\theta,b,\ell}^{(h=q)}\) for the system quorum time. Along each sample path, the number of scheduled attempts to a peer satisfies
\[
  N_b(Q_{\theta,b}(\ell))
  =\lfloor K_b(Q_{\theta,b}(\ell))\rfloor+1
  \le K_b(Q_{\theta,b}(\ell))+1.
\]
Corollary~\ref{cor:universal-upper-bound} therefore gives
\[
  C_{\theta,b}(\ell)\ \le\ m\,\mathbb E\!\bigl[N_b(Q_{\theta,b}(\ell))\bigr]\ \le\ m\,\mathbb E\!\bigl[K_b(Q_{\theta,b}(\ell))+1\bigr]\ =\ m\,\mathbb E[K_b(Q_{\theta,b}(\ell))] + m.
\]
The map \(K_b\) is concave for \(b>1\) and linear for \(b=1\): writing \(\alpha:=(b-1)/\theta>0\), we have \(K_b(t)=\ln(1+\alpha t)/\ln b\) with \(K_b''(t)=-\alpha^2/\bigl[(1+\alpha t)^2\ln b\bigr]\le 0\) (and \(K_1(t)=t/\theta\)). By Jensen's inequality, \(\mathbb E[K_b(Q_{\theta,b}(\ell))]\le K_b\bigl(\mathbb E[Q_{\theta,b}(\ell)]\bigr)=K_b(\bar Q_{\theta,b}(\ell))\), with equality when \(b=1\). Hence
\[
  C_{\theta,b}(\ell)\le m\bigl(K_b(\bar Q_{\theta,b}(\ell))+1\bigr)
  \quad\Longrightarrow\quad
  \Phi_{\theta,b}(\ell)\le m\,\frac{K_b(\bar Q_{\theta,b}(\ell))}{\bar Q_{\theta,b}(\ell)}+\frac{m}{\bar Q_{\theta,b}(\ell)}.
\]
The map \(t\mapsto K_b(t)/t\) is nonincreasing on \((0,\infty)\) for every \(b\ge 1\): for \(b=1\), \(K_1(t)/t\equiv 1/\theta\); for \(b>1\), set \(\alpha:=(b-1)/\theta\) and compute
\[
  \frac{d}{dt}\!\left(\frac{\log_b(1+t\alpha)}{t}\right)
  =\frac{1}{t^2\ln b}\!\left[\frac{t\alpha}{1+t\alpha}-\ln(1+t\alpha)\right]<0,
\]
using \(\ln(1+u)>u/(1+u)\) for \(u>0\). Hence \(K_b(\bar Q)/\bar Q\le K_b(d_0)/d_0\) by \(\bar Q\ge d_0\) (minimum-RTT condition), and \(1/\bar Q\le 1/d_0\). Combining,
\[
  \Phi_{\theta,b}(\ell)\ \le\ \frac{m K_b(d_0)}{d_0}+\frac{m}{d_0}.
\]
For \(b>1\), the condition \(\theta>\theta_{\mathrm{stab}}(b)=d_0(b-1)/(b^{L_{\max} d_0/m-1}-1)\) rearranges to \(K_b(d_0)<L_{\max} d_0/m-1\), and substitution yields \(\Phi_{\theta,b}(\ell)<L_{\max}\) for all \(\ell\). For \(b=1\), \(\theta>m/(L_{\max}-m/d_0)\) gives \(K_1(d_0)/d_0=1/\theta\) and the same bound \(\Phi_\theta(\ell)\le m/\theta+m/d_0<L_{\max}\). In both cases every fixed point of \(\Gamma_{\theta,b}\) is strictly below \(L_{\max}\), so \(\ell^\star(\theta,b)<L_{\max}\) and \(\theta_c(b)\le\theta_{\mathrm{stab}}(b)\). The \(b\downarrow 1\) limit \(b^u-1\sim u(b-1)\) gives \(\theta_{\mathrm{stab}}(b)\to m/(L_{\max}-m/d_0)\), confirming continuity of the bound at \(b=1\).

\paragraph*{Lower bound (periodic case \(b=1\)): \(\theta_c(1)\ge c_{n,m,q}/L_{\max}\).}
Throughout this part we use the body's BFT specialization \(h=q\). Fix any \(\ell\in[0,L_{\max}]\) and work with the periodic schedule (\(b=1\)). The continuous reply laws give zero probability of a reply at a scheduled send epoch, and requests are counted strictly before the stopping events. Under accept-late-replies semantics a validator issues a request to a peer only until that peer's first reply arrives, so at each epoch \(0,\theta,2\theta,\dots\) it sends to exactly its \emph{unresolved} peers (those from which it has not yet received a reply); we lower-bound \(M^{(q)}_{\theta,\ell}\) by counting only these requests. Consider any retry epoch \(k\theta<Q^{(q)}_{\theta,\ell}\) (the system quorum has not yet formed). At such an epoch:
\emph{(a)} fewer than \(q\) validators have advanced, so at least \(n-q+1\) validators are unadvanced; and
\emph{(b)} each unadvanced validator has received at most \(q-2\) peer replies (otherwise it would have advanced), hence has at least \(m-q+2\) unresolved peers, to each of which it sends a request at this epoch.
The number of requests sent system-wide at epoch \(k\theta\) is therefore at least \((n-q+1)(m-q+2)\). Summing over the \(\lceil Q^{(q)}_{\theta,\ell}/\theta\rceil\) epochs in \([0,Q^{(q)}_{\theta,\ell})\) gives, almost surely,
\[
  M^{(q)}_{\theta,\ell}\ \ge\ (n-q+1)(m-q+2)\,\Bigl\lceil \tfrac{Q^{(q)}_{\theta,\ell}}{\theta}\Bigr\rceil\ \ge\ (n-q+1)(m-q+2)\,\frac{Q^{(q)}_{\theta,\ell}}{\theta}.
\]
Dividing by \(n\), taking expectations, and writing \(c_{n,m,q}:=(n-q+1)(m-q+2)/n\),
\[
  C(\theta,\ell)=\tfrac1n\mathbb E[M^{(q)}_{\theta,\ell}]\ \ge\ \frac{c_{n,m,q}}{\theta}\,\bar Q(\theta,\ell)
  \quad\Longrightarrow\quad
  \Phi_\theta(\ell)=\frac{C(\theta,\ell)}{\bar Q(\theta,\ell)}\ \ge\ \frac{c_{n,m,q}}{\theta},
\]
the implication being valid because the lower bound on \(C\) scales linearly with \(\bar Q\) (uniformly in \(\ell\)). If \(\theta<c_{n,m,q}/L_{\max}\), then \(\Phi_\theta(\ell)>L_{\max}\) for all \(\ell\), so \(\Gamma_\theta(\ell)=L_{\max}\) and \(\ell^\star(\theta)=L_{\max}\); hence \(\theta_c(1)\ge c_{n,m,q}/L_{\max}\). In the BFT scaling, \(c_{n,m,q}=(f+1)^2/(3f+1)\sim m/9\);
Remark~\ref{rem:exp-lower-bound} states the condition under which the two
bounds are of the same order. This linear-in-duration counting argument
is specific to periodic retries. The following argument proves positivity
for general backoff.

\paragraph*{Positivity for general backoff.}
Fix \(\theta_0>0\) and write
\(Q_\star:=\bar Q(\theta_0,b,L_{\max})<\infty\), which is finite by
Lemma~\ref{lem:load-continuity}. The reply laws are stochastically ordered
in load, so a common-quantile coupling makes the quorum time
nondecreasing in \(\ell\). The timeout coupling also makes it
nondecreasing in \(\theta\). Consequently
\[
  \bar Q(\theta,b,\ell)\le Q_\star
  \quad\text{for }0<\theta\le\theta_0,\quad 0\le\ell\le L_{\max}.
\]
Before \(d_0\), no peer has replied and no validator has advanced.
Every one of the \(nm\) directed pairs therefore sends a request at
every epoch strictly before \(d_0\). Writing
\(N_b^<(d_0):=\#\{k\ge0:s_k(\theta,b)<d_0\}\), we obtain
\[
  \inf_{0\le\ell\le L_{\max}}\Phi_{\theta,b}(\ell)
  \ge\frac{mN_b^<(d_0)}{Q_\star}\longrightarrow\infty
  \qquad(\theta\downarrow0).
\]
Thus \(\Gamma_{\theta,b}\equiv L_{\max}\) for all sufficiently small
\(\theta\), proving \(\theta_c(b)>0\). This bound is uniform in load
and uses no monotonicity of \(\Phi\) in \(\ell\).
\end{proof}

\begin{proof}[Proof of Corollary~\ref{cor:finite-boundary-loss}]
Fix \(0<\ell_0<L_{\max}\) with \(r:=1-p_{\ell_0}>0\), and let
\(a=(m-q+2)(n-q+1)\). Select \(n-q+1\) validators and
\(m-q+2\) directed peer pairs for each. If the initial attempts on all
these pairs fail, fewer than \(q\) validators can advance before the
first retry. This event has probability \(r^a\), so
\(\bar Q(\theta,b,\ell_0)\ge\theta r^a\).
The request-count coupling in the proof of
Lemma~\ref{lem:timeout-monotone} gives
\(C(\theta,b,\ell_0)\le C(\theta_0,b,\ell_0)<\infty\) for
\(\theta\ge\theta_0>0\). Therefore
\(\Phi_{\theta,b}(\ell_0)\to0\) as \(\theta\to\infty\).
Eventually \(\Gamma_{\theta,b}(\ell_0)<\ell_0\), and
Lemma~\ref{lem:scalar-fixed-point} places the least fixed point below
\(\ell_0<L_{\max}\).
\end{proof}

\subsection{Numerical checks for the load-feedback experiments}\label{app:simulation-diagnostics}

For the equilibrium comparisons in Section~\ref{sec:critical-timeout-residuals}, we bracket the first sampled crossing of \(\Gamma_{\theta,b}(\ell)-\ell\) on a \(65\)-point load grid and refine that bracket numerically. Increasing the grid from \(33\) to \(65\) points changes the computed equilibrium by at most \(0.006\) requests/s/validator. This agreement does not exclude an earlier tangential root or narrowly separated crossings, so the search does not certify that the computed equilibrium is the least one.

The exponential success law clipped at \(L_{\max}=3000\) has \(p_\star=e^{-1.2}\). For \(n=100\), \(m=99\), and \(q=h=67\), the exponent in Assumption~\ref{ass:load-response} is \(a=(n-h+1)(m-q+2)=1156\), and \(b(1-p_\star)^a<1\) for each tested base \(b\in\{1,2,4\}\). For the explicit-bound experiments with \(n=10\), the corresponding exponent is \(a=16\), and the same condition holds.

\paragraph*{Comparison across observation periods.}
For \(n=100\), the numerically calculated saturation thresholds are \(26.65\), \(8.41\), and \(2.83\)ms for \(b=1,2,4\), respectively. Table~\ref{tab:feedback-observation-periods} compares the two configurations examined with \(80\)-second runs. Every estimate uses \(30\) independent runs and excludes the first half of each run. The \(40\)-second estimates are from the supplemental sweep that repeats all load-feedback configurations at this duration. At \(b=4\), \(\theta=2.83\)ms, the measured rate exceeds \(L_{\max}=3000\) at every observation period, although the equilibrium prediction is slightly below it. Extending the runs does not eliminate this discrepancy. The simulation uses a two-second traffic window and a nonlinear success law, whereas the equilibrium calculation uses a constant load; the experiments do not isolate which feature causes the difference or establish convergence to a stationary regime.

\begin{table}[htbp]
\centering
\caption[Request rates across observation periods]{Predicted and measured request rates, in requests/s/validator, for the two configurations with \(80\)-second checks. Values are rounded means and \(95\%\) confidence-interval half-widths over \(30\) independent runs. Measurements use the second half of each run.}
\label{tab:feedback-observation-periods}
\small
\begin{tabular}{rrrrrr}
\toprule
\(b\) & \(\theta\) (ms) & Prediction & \(20\)s & \(40\)s & \(80\)s \\
\midrule
4 & 2.83 & 2999.77 & \(3075\pm3\) & \(3060\pm1\) & \(3063\pm1\) \\
2 & 9.50 & 2913.58 & \(2935\pm2\) & \(2942\pm1\) & \(2941\pm1\) \\
\bottomrule
\end{tabular}
\end{table}

\subsection{Cancel-and-restart timeout semantics}\label{app:restart}

\begin{definition}[Per-peer completion time under cancel-and-restart]\label{def:restart}
Fix \(\theta>0\). For a single peer, let \(\xi\in[0,\infty]\) be the attempt-completion time with
\(
\mathbb P(\xi\le t)=pD(t)
\)
for \(t\ge 0\) (i.e., \(\xi=+\infty\) with probability \(1-p\)). Under cancel-and-restart, attempts start at times \(0,\theta,2\theta,\dots\); an attempt counts as a success only if it completes within \(\theta\) of its start, otherwise it is canceled and does not yield a usable reply.
Let \(\{\xi_k\}_{k\ge 0}\) be i.i.d.\ copies of \(\xi\), and define the completion time
\[
  R_\theta := \inf\{k\theta+\xi_k:\ \xi_k\le \theta\}\in[0,\infty],
\]
with the convention \(\inf\emptyset=+\infty\).
\end{definition}

\begin{proposition}[Exact law and mean under cancel-and-restart]\label{prop:restart-law}
Assume \(pD(\theta)>0\). Let \(R_\theta\) be as in Definition~\ref{def:restart}. For \(t\ge 0\), write \(t=k\theta+u\) with \(k=\lfloor t/\theta\rfloor\) and \(u\in[0,\theta)\). Then
\begin{equation}\label{eq:restart-cdf}
  \mathbb P(R_\theta\le t)=1-(1-pD(\theta))^{k}\,(1-pD(u)),
\end{equation}
and the mean completion time is
\begin{equation}\label{eq:restart-mean}
  \mathbb E[R_\theta]=\frac{\mathbb E[\min\{\xi,\theta\}]}{\mathbb P(\xi\le \theta)}
  =\frac{\int_{0}^{\theta}\bigl(1-pD(s)\bigr)\,ds}{pD(\theta)}.
\end{equation}
Moreover, the expected number of attempts launched until completion is \(1/(pD(\theta))\).
\end{proposition}

\begin{proof}
For \eqref{eq:restart-cdf}, note that \(R_\theta>t\) iff: no attempt among the first \(k\) full intervals succeeds within its \(\theta\)-window (probability \((1-pD(\theta))^{k}\)), and the \((k+1)\)-st attempt does not succeed within time \(u\) (probability \(1-pD(u)\)); independence of attempts yields
\(
\mathbb P(R_\theta>t)=(1-pD(\theta))^{k}(1-pD(u)).
\)
Taking complements gives \eqref{eq:restart-cdf}.

For \eqref{eq:restart-mean}, view the process as a renewal with i.i.d.\ cycles of duration \(\min\{\xi,\theta\}\): if \(\xi\le\theta\) the cycle ends with success at time \(\xi\), otherwise it ends with a timeout at time \(\theta\) and restarts. The success probability per cycle is \(\mathbb P(\xi\le\theta)=pD(\theta)\). The standard renewal identity yields \(\mathbb E[R_\theta]=\mathbb E[\min\{\xi,\theta\}]/\mathbb P(\xi\le\theta)\), and \(\mathbb E[\min\{\xi,\theta\}]=\int_0^\theta \mathbb P(\xi>s)\,ds=\int_0^\theta (1-pD(s))\,ds\).
Finally, the number of cycles until the first success is geometric with mean \(1/\mathbb P(\xi\le\theta)=1/(pD(\theta))\).
\end{proof}

\begin{remark}[Restart penalty for ``slow-start'' distributions]
Equation \eqref{eq:restart-mean} shows an explicit restart penalty when \(D(\theta)\) is small: very small timeouts imply many restarts before any success is likely.
In particular, if \(D(\theta)=o(\theta)\) as \(\theta\downarrow 0\) (e.g.\ lognormal RTTs), then \(\mathbb E[R_\theta]\to\infty\) as \(\theta\downarrow 0\).
This captures the intuition that restarting ``from scratch'' can be harmful for non-memoryless delay distributions.
\end{remark}

\end{document}